# $NbCl_5$-Mediated Native Oxide Etching and In Situ ALD Capping of Niobium Thin Films for Superconducting Quantum Devices

Hachem Lamrani-Alaoui[1], Patrick Abgrall[2], Denis Vion[2], Yunlin Zheng[3], David Hrabovsky[4] and Yasmine Kalboussi[1*]

[1]Université Paris-Saclay, CEA, Institut de Recherche sur les Lois Fondamentales de l’Univers (IRFU), 91191 Gif-sur-Yvette, France.

[2]Quantronics Group, Université Paris-Saclay, CEA, CNRS, Service de Physique de l’État Condensé (SPEC), UMR 3680, 91191 Gif-sur-Yvette Cedex, France.

[3]Sorbonne Université, CNRS, Institut des Nanosciences de Paris (INSP), UMR 7588, 75252 Paris Cedex 05, France.

[4]Plateforme de Mesures Physiques à Basses Températures (MPBT), Sorbonne Université, 75252 Paris Cedex 05, France.

*Corresponding author: Yasmine.kalboussi@cea.fr

## ABSTRACT

The performance of superconducting quantum devices depends strongly on the quality of their surfaces and interfaces. In niobium-based devices, the native oxide and its associated defects have been identified as sources of microwave loss through two-level systems (TLS). Here, we investigate pulsed $NbCl_5$ vapor etching of native niobium oxide, followed immediately by $Al_2O_3$ capping via atomic layer deposition (ALD) in the same reactor without intermediate air exposure. We characterize the treated surfaces and films using X-ray photoelectron spectroscopy (XPS), X-ray diffraction (XRD), and electrical transport measurements. The surface chemistry after treatment depends on $NbCl_5$ pulse count, purge duration, and processing temperature. By varying these parameters, we identify conditions (180 °C, 50 $NbCl_5$ pulses, and 25 $Al_2O_3$ ALD cycles) that combine strong pentoxide suppression, ultrathin passivation, and only a modest reduction in the superconducting critical temperature (from 9.18 to 9.00 K). At 180 °C, the metallic Nb contribution reaches approximately 80% of the fitted Nb 3d signal beneath a $\sim 2$ nm $Al_2O_3$ cap. In contrast, processing at 250 °C results in pronounced lattice expansion and degradation of superconducting properties. Our optimized process is a promising route for engineering Nb surfaces in superconducting resonators and qubits.

**KEYWORDS:** niobium; niobium pentachloride ($NbCl_5$); native oxide; gas-phase etching; atomic layer deposition; superconducting quantum circuits

# 1. INTRODUCTION

Superconducting circuits are a leading platform for quantum information processing, but coherent operations remain limited by energy relaxation and dephasing of quantum superpositions of states. At the microwave frequencies and low powers relevant to qubit operation, two-level systems (TLS) in amorphous dielectrics can absorb energy and contribute to relaxation [1,2]. Even nanometer-scale dielectric layers can contribute appreciably to this loss, especially near qubit electrode edges and gaps, where the electric field is concentrated [3,4].

Aluminum (Al), niobium (Nb), and tantalum (Ta) are among the most widely investigated superconductors for quantum circuits. Niobium is of particular interest because of its relatively high superconducting transition temperature ($T_c \approx 9.2$ K) and compatibility with standard microfabrication processes. However, air-exposed niobium forms a chemically complex native oxide. Surface analyses place NbO and $NbO_2$ nearer the metal and $Nb_2O_5$ toward the surface [5–7]. This native oxide has been linked to microwave loss at low fields [8], and oxygen vacancies in the amorphous pentoxide have been proposed as one source of TLS loss [9]. The long coherence times achieved with Ta-based transmon qubits further illustrate the importance of the superconducting metal and its interfaces [10].

For Nb-based devices, removing the native oxide is therefore a practical way to reduce microwave loss. However, oxide removal alone is insufficient as the freshly exposed surface rapidly reoxidizes upon air exposure. Hydrofluoric-acid etching raised the single-photon internal quality factor of Nb resonators from about $1 \times 10^6$ to $7 \times 10^6$ when samples returned to vacuum within 16 min; the gain diminished as the oxide regrew in air [11]. In bulk Nb superconducting radio-frequency (SRF) cavities, a 10 h vacuum treatment at 650 °C led to partial crystallization of the surface niobium oxide and reduced TLS loss by roughly an order of magnitude, with the reduction persisting after air exposure and high-pressure rinsing [12]. Nitrogen plasma passivation formed a nitride-rich surface and reduced TLS loss in Nb resonators by about a factor of four, with the improvement retained after 15 days in air [13].

A complementary strategy is to cap Nb to limit native oxide formation. Encapsulation with Al, Ta, TiN, or Au has improved relaxation times in Nb transmons [14]. Self-assembled monolayers [15] and Ru caps [16] have also been investigated for Nb resonators. In our previous work, depositing a 10 nm $Al_2O_3$ cap by atomic layer deposition (ALD) and then annealing at 650 °C under high vacuum reduced TLS losses in three-dimensional Nb resonators. Measurements on $Al_2O_3$-coated Nb samples showed that annealing reduced the amount of pre-existing $Nb_2O_5$ beneath the cap [17]. These findings motivated the choice of $Al_2O_3$ as a passivation layer in the present study. However, the 650 °C anneal is difficult to integrate into qubit fabrication because high-temperature processing can alter both the superconducting properties of Nb thin films and the electrical characteristics of Josephson junctions. This motivates a lower-temperature sequence in which the native oxide is etched first and the freshly treated surface is capped in situ before air exposure.

In a separate study, Mahuli et al. [18] combined atomic layer etching (ALE) with in situ ALD to reduce TLS-associated loss in fully fabricated Al-on-Si devices. Treated transmons reached a median $T_1 = 196 \pm 22$ μs, and the improvements persisted for several months. On Nb, the native oxide contains several oxidation states, so developing an etch-and-cap sequence requires a different chemistry that suppresses the pentoxide while preserving the superconducting properties of the underlying film.

Niobium pentachloride ($NbCl_5$) offers a chemical route to etch Nb oxide. Elers et al. [19] attributed the difficulty of depositing niobium oxide from $NbCl_5$ to the formation of stable oxychloride intermediates. Knapas et al. [20] subsequently showed that $NbCl_5$ vapor etches ALD-grown $Nb_2O_5$ films at 250 °C, producing volatile $NbOCl_3$. The native oxide on Nb films is chemically more complex than ALD-grown $Nb_2O_5$. It contains a pentoxide-rich outer region, with niobium oxides in lower oxidation states closer to the metal, so its response to $NbCl_5$ may vary as the treatment progresses. The challenge is to determine whether $NbCl_5$ treatment followed by in situ $Al_2O_3$ capping can suppress the native pentoxide at lower processing temperatures while limiting chlorine retention at the interface and preserving the superconducting properties of the underlying film.

Here, we investigate $NbCl_5$ pulsed vapor etching with immediate in situ $Al_2O_3$ capping in a single thermal ALD reactor. We vary the $NbCl_5$ pulse count, purge duration, processing temperature, and the number of ALD cycles to determine how each affects the final interface. After air exposure, X-ray photoelectron spectroscopy (XPS) probes the surface oxide composition and residual chlorine content, whereas X-ray diffraction (XRD) and electrical transport measurements assess how the treatment affects the structure and superconducting properties of the Nb film. We also apply the treatment to electropolished bulk Nb and Ta to test whether the sequence can suppress the native pentoxide on these surfaces. Rather than maximizing oxide removal alone, our objective is to identify processing conditions that simultaneously control interfacial chemistry and preserve the superconducting properties of the underlying Nb film.

# 2. EXPERIMENTAL METHODS

## 2.1. Sample Preparation

Niobium thin films with nominal thicknesses of 100 and 200 nm were deposited at room temperature by DC magnetron sputtering in an Alcatel system on precleaned 2-inch c-plane sapphire wafers. Untreated samples from the same deposition runs served as references. More details about the sample preparation are given in Section S1 of the Supporting Information.

## 2.2. Process Sequence

$NbCl_5$ vapor treatment and $Al_2O_3$ deposition were performed in the same thermal ALD reactor without intermediate air exposure. Each $NbCl_5$ pulse lasted 0.50 s and was followed by an $N_2$ purge. Unless otherwise specified, the $Al_2O_3$ cap was grown using 25 ALD cycles of trimethylaluminum (TMA) and $H_2O$. We denote each process by $P(T, t_{\text{therm}}, N_{\text{NbCl5}}, t_{\text{purge}}, t_{\text{hold}}, N_{\text{Al2O3}}, \text{venting})$, where the arguments specify the temperature, thermalization time, $NbCl_5$ pulse count, purge duration, hold before ALD, ALD cycle count, and venting procedure. The full sequence and reactor settings are given in Section S1 of the Supporting Information. Safety note: $NbCl_5$ is corrosive and reacts with moisture to release HCl, and TMA is pyrophoric and reacts violently with water. Both precursors must be handled under inert atmosphere with appropriate exhaust treatment.

## 2.3. Characterization

X-ray photoelectron spectroscopy (XPS) was performed ex situ, typically after several days in air. For capped films, the spectra were acquired through the $Al_2O_3$ overlayer. The fitted Nb 3d component areas are reported as fractions of the total fitted Nb 3d area, and the Cl fraction is reported as Cl/(Nb + Cl) using sensitivity-corrected peak areas. X-ray reflectivity (XRR) was used to determine cap thickness, and X-Ray diffraction (XRD) probed the out-of-plane and in-plane lattice spacings. The superconducting transition temperature, $T_c$, was defined by the 50% resistance criterion, and the residual resistivity ratio (RRR) as $R$(300 K)/$R$(10 K). Full characterization and fitting details are given in Section S2 of the Supporting Information.

# 3. RESULTS AND DISCUSSION

## 3.1. Native Oxide Suppression and Chlorine Retention

The effectiveness of $NbCl_5$ treatment depends on the extent of native pentoxide removal and the amount of residual chlorine at the surface. To assess both effects, we used the process $P$($T$ = 250 °C, $t_{therm}$ = 1 h, $N_{NbCl5}$, $t_{purge}$ = 10 s, $t_{hold}$ = 10 min, $N_{Al2O3}$ = 25, “cool”) (see Section 2.2), varying only the pulse number $N_{NbCl5}$ from 10 to 500.

Figure 1 shows representative spectra and fits for each condition. Figure 2a summarizes the fitted Nb 3d chemical-state fractions for the untreated air-exposed reference, the 0-pulse control heated and capped without $NbCl_5$ exposure, and the pulse series. Figure 2b shows the corresponding Cl/(Nb + Cl) fraction derived from the sensitivity-corrected Cl 2p and Nb 3d peak areas. To assess sample-to-sample reproducibility and spatial uniformity, selected treatments were repeated on separate Nb samples, and XPS spectra were acquired at multiple locations where available. For the conditions investigated in replicate, the fitted Nb 3d chemical-state distributions showed limited spatial variation within individual samples and good reproducibility across independently treated samples.

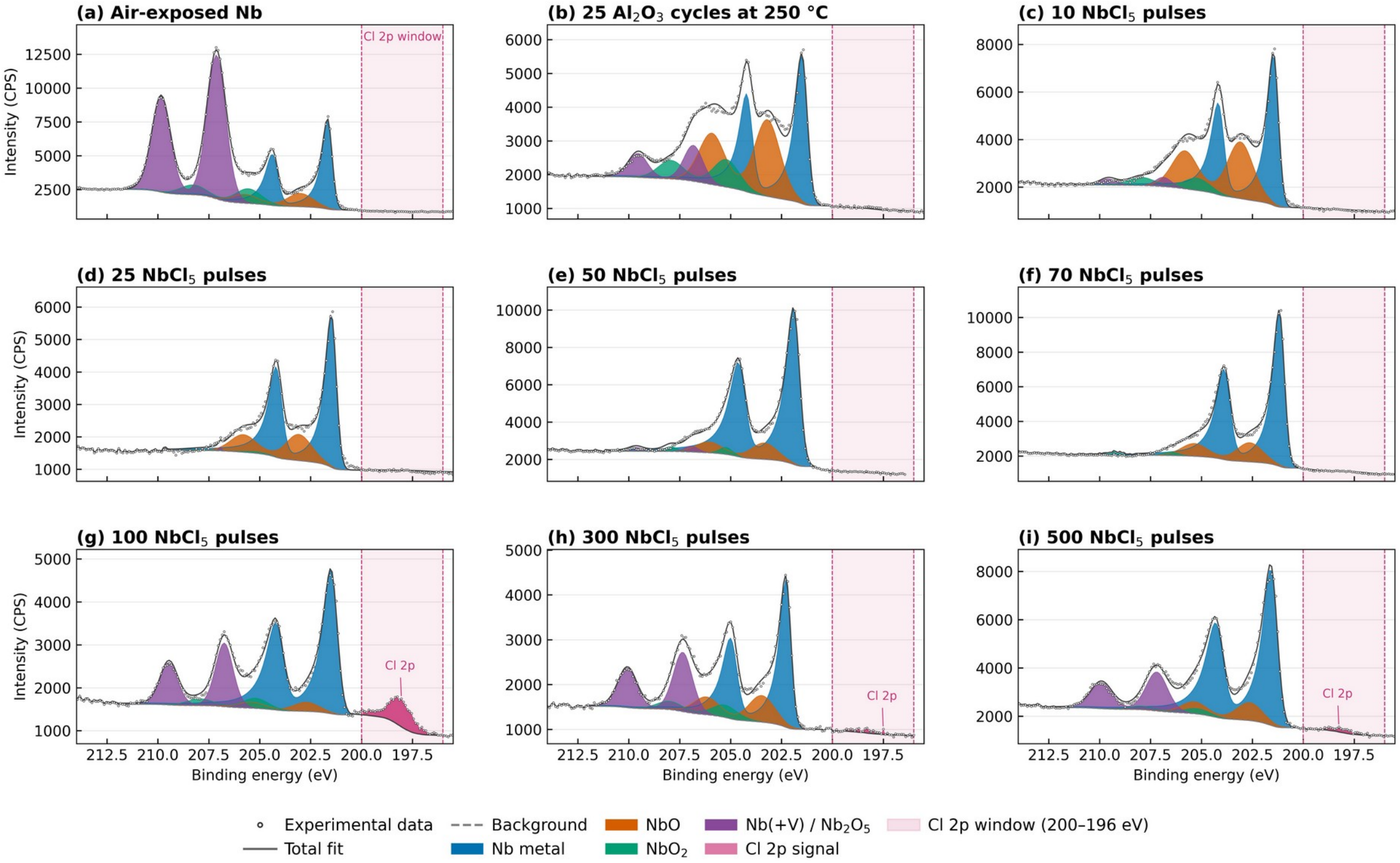

**Figure 1. Representative XPS spectra for the conditions quantified in Figure 2.** (a) Air-exposed Nb and (b) Nb capped with 25 $Al_2O_3$ ALD cycles at 250 °C, both without $NbCl_5$ exposure. (c–i) Nb treated with 10, 25, 50, 70, 100, 300, and 500 $NbCl_5$ pulses, respectively. Open circles show the experimental data, the solid gray line shows the total Nb 3d fit, and the dashed line indicates the background. Colored components correspond to metallic Nb (blue), NbO (orange), $NbO_2$ (green), and Nb(+V) (purple). Pink shading marks the Cl 2p binding-energy window (200–196 eV). The magenta-filled features in panels (g–i) serve as visual guides to the Cl 2p signal and are excluded from the Nb 3d fit.

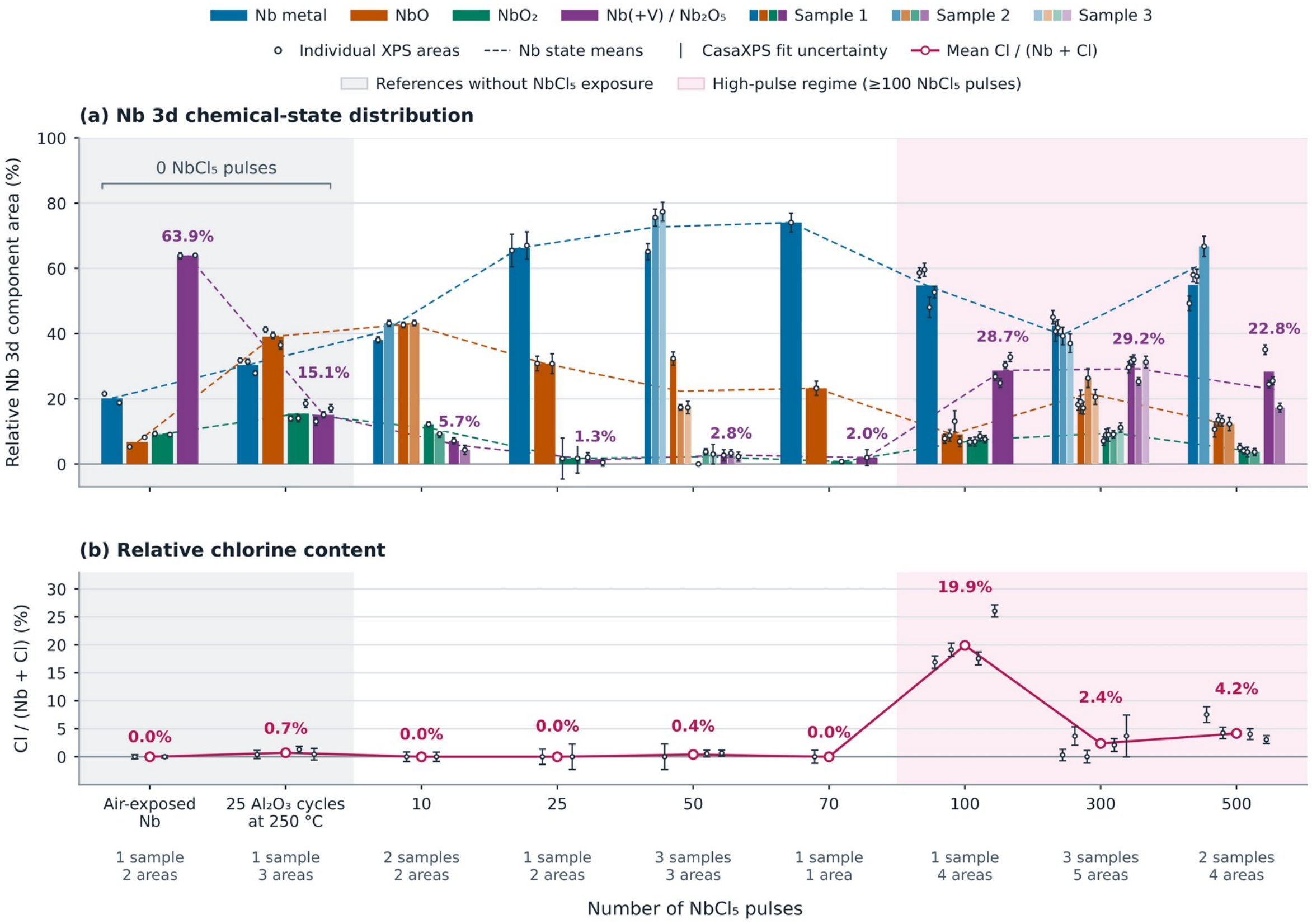

**Figure 2. Evolution of the Nb 3d chemical-state distribution and relative chlorine content with $NbCl_5$ pulse number.** (a) Fitted Nb 3d component areas expressed as percentages of the total fitted Nb 3d area. The Nb(+V) component is assigned to $Nb_2O_5$ in the air-exposed reference and may also include contributions from niobium oxychlorides after $NbCl_5$ treatment. Colors identify the different chemical states, while progressively lighter shades distinguish independently treated samples. Numerical labels indicate the mean Nb(+V) contribution. (b) Relative chlorine content, Cl/(Nb + Cl), calculated from sensitivity-factor-corrected Cl 2p and Nb 3d peak areas. Open circles denote individual XPS analysis areas, and error bars indicate CasaXPS fitting uncertainties. Dashed lines in (a) and the solid line in (b) connect condition averages with equal weight given to each sample. Gray shading indicates references without $NbCl_5$ exposure, and pink shading highlights the high-pulse regime (≥100 pulses).

In the air-exposed reference, $Nb_2O_5$ accounts for 64% of the fitted Nb 3d area, consistent with the predominance of pentoxide in the outer native oxide of Nb [6,21]. In the 0-pulse control, the $Nb_2O_5$ contribution falls to approximately 15% after heating and $Al_2O_3$ deposition at 250 °C, while NbO accounts for approximately 40% of the fitted area (Figure 2a). We previously observed a similar shift toward suboxides after $Al_2O_3$ ALD on Nb at 250 °C [17]. In situ studies have also shown that vacuum heating can partially reduce native $Nb_2O_5$ [6,22]. The first $NbCl_5$ pulses may therefore encounter an oxide already enriched in suboxides as a result of thermalization. This control highlights the importance of distinguishing $NbCl_5$-mediated etching from the chemical and thermal modifications associated with the capping process itself.

After 10 $NbCl_5$ pulses, the $Nb_2O_5$ contribution decreases further, and metallic Nb and NbO each account for approximately 40% of the Nb 3d area. The clearest suppression of the pentoxide signal occurs between 25 and 70 pulses. In this range, metallic Nb accounts for approximately 65–75% of the area, NbO is the main remaining oxide contribution, and the relative chlorine fraction stays low. At 25 pulses, the small fitted $Nb_2O_5$ contribution lies within the fitting uncertainty. At 50 pulses, the mean pentoxide contribution is reduced to approximately 3%. Interestingly, increasing the $NbCl_5$ exposure beyond this range does not lead to further oxide suppression. Instead, a qualitatively different chemical regime emerges. At 100 pulses, the high-binding-energy Nb 3d component rises to approximately 30% of the fitted area, coinciding with the highest Cl/(Nb + Cl) fraction in the series, approximately 20% averaged over four areas of one sample. From 100 pulses onward, we use the broader designation Nb(+V) because both $Nb_2O_5$ and niobium oxychlorides could contribute to this component.

Elers et al. [19] linked the difficulty of depositing niobium oxide from $NbCl_5$ to the stability of oxychloride intermediates. In their study of $Nb_2O_5$ etching by $NbCl_5$, Knapas et al. [20] identified volatile $NbOCl_3$ as a reaction product and considered a second pathway leading to solid $NbO_2Cl$. The two pathways are given in Equations (1) and (2).

$$Nb_2O_5(s) + 3\ NbCl_5(g) \rightarrow 5\ NbOCl_3(g) \tag{1}$$

$$2\ Nb_2O_5(s) + NbCl_5(g) \rightarrow 5\ NbO_2Cl(s) \tag{2}$$

Formation of volatile $NbOCl_3$ provides a route for oxide removal, while formation of solid $NbO_2Cl$ could retain chlorine at the interface. The simultaneous rise in the Nb(+V) and Cl signals at 100 pulses is consistent with retention of an oxychloride formed during $NbCl_5$ exposure. At 300 and 500 pulses, Cl/(Nb + Cl) falls to a few percent, while the Nb(+V) contribution remains appreciable. Given that the native $Nb_2O_5$ was nearly completely removed after 25 $NbCl_5$ pulses, any $Nb_2O_5$ contributing to the Nb(+V) signal at higher pulse numbers may have regrown during subsequent air exposure if the $Al_2O_3$ cap did not fully prevent reoxidation. Oxychloride formed during $NbCl_5$ exposure may also contribute to this signal. These observations suggest that excessive $NbCl_5$ exposure may compromise the final interface chemistry, despite the effective suppression of the native pentoxide achieved at lower pulse numbers.

Overall, at 250 °C, 50 $NbCl_5$ pulses followed by 25 $Al_2O_3$ ALD cycles (~2 nm) provided a favorable combination of native pentoxide suppression and low residual chlorine content, with no significant $Nb_2O_5$ component resolved by XPS. To further investigate the origin of the increased Nb(+V) and residual chlorine signals observed at higher pulse numbers, we examined the influence of the $Al_2O_3$ capping layer thickness and the $N_2$ purge duration between successive $NbCl_5$ pulses (Supporting Information, Sections S3.1 and S3.2, respectively). We also extended the treatment to bulk Nb and Ta to assess its applicability to other superconducting surfaces (Supporting Information, Sections S4.1 and S4.2, respectively). Having established a favorable exposure range at 250 °C, the next question was whether comparable pentoxide suppression could be achieved at substantially lower temperatures.

## 3.2. Low-Temperature Processing Window for Native Oxide Suppression

Knapas et al. [20] demonstrated $NbCl_5$ etching of ALD-grown $Nb_2O_5$ films at 250 °C. An important question for superconducting devices is whether this chemistry can be extended to native Nb oxides at lower temperatures, thereby reducing the thermal budget of the treatment. Based on the balance between pentoxide suppression and low residual chlorine established in Section 3.1, we selected 50 $NbCl_5$ pulses with 10 s $N_2$ purges, followed by 25 $Al_2O_3$ ALD cycles. To limit the time spent at each processing temperature, we shortened the thermalization time to 15 min, began $Al_2O_3$ deposition immediately after the final $NbCl_5$ purge ($t_{\text{hold}} = 0$), and vented the reactor as soon as the final ALD cycle ended. We thus used process $P(T$, $t_{\text{therm}} = 15$ min, $N_{\text{NbCl5}} = 50$, $t_{\text{purge}} = 10$ s, $t_{\text{hold}} = 0$, $N_{\text{Al2O3}} = 25$, “vent”) (see Section 2.2), varying the temperature from 130 to 250 °C to identify the lowest temperature at which this sequence strongly suppressed the $Nb_2O_5$ signal after air exposure.

A remarkably sharp change in surface chemistry was observed between 150 and 180 °C (Figure 3). $Nb_2O_5$ dominated the spectra at 130 and 150 °C, accounting for approximately 70% and 55% of the fitted area, respectively. Increasing the processing temperature by only 30 °C, from 150 to 180 °C, resulted in a metal-dominated spectrum, with metallic Nb accounting for approximately 79% of the fitted Nb 3d area. The fitted $Nb_2O_5$ and $NbO_2$ contributions were consistent with zero within the fitting uncertainty, and NbO became the principal remaining oxide. This transition was reproducibly observed across independently treated samples. A similar chemical-state distribution was obtained at 200 °C. At 250 °C, the metallic Nb contribution decreased to approximately 75%, accompanied by a small increase in the fitted $Nb_2O_5$ contribution.

To assess whether this change could arise from differences in attenuation through the $Al_2O_3$ overlayer, we examined the cap thickness using X-ray reflectivity. The measurements showed that 25 ALD cycles produced $Al_2O_3$ caps of similar thickness at all temperatures tested. A representative XRR fit for the sample processed at 180 °C yields an $Al_2O_3$ thickness of 1.85 nm (Figure S1, Supporting Information), corresponding to an approximately 2 nm capping layer. This result is consistent with the narrow range of growth per cycle reported by Ham et al. [23] for TMA/$H_2O$ ALD under saturated conditions between 80 and 250 °C. Thus, the comparable cap thicknesses make differences in photoelectron attenuation through the $Al_2O_3$ an unlikely explanation for the abrupt change in the Nb 3d spectra.

The marked temperature dependence of pentoxide suppression may be related to the volatility of the reaction products. Knapas et al. [20] identified gaseous $NbOCl_3$ during the reaction of $Nb_2O_5$ with $NbCl_5$ at 250 °C. In the related $Ta_2O_5$–$NbCl_5$ system, equilibrium calculations by Ojala et al. [24] showed that the relative amounts of solid and gaseous niobium oxychlorides depend on temperature. An increase in $NbOCl_3$ volatility with temperature could facilitate its removal during the $N_2$ purge and contribute to the sharp decrease in the fitted $Nb_2O_5$ fraction between 150 and 180 °C.

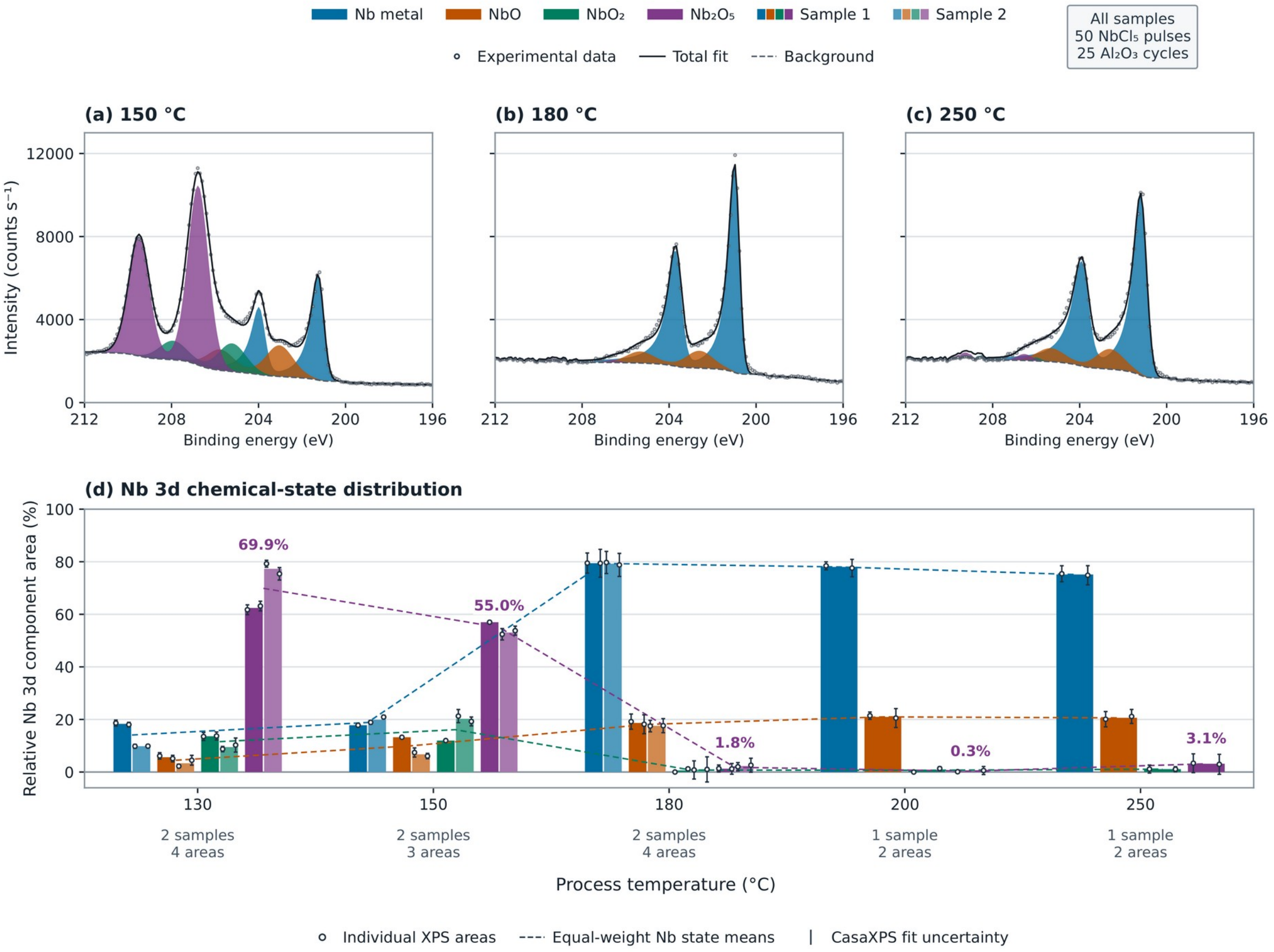

**Figure 3. Effect of processing temperature on the Nb chemical states after $NbCl_5$ treatment and in situ $Al_2O_3$ passivation.** (a–c) Representative Nb 3d XPS spectra acquired after processing at 150, 180, and 250 °C, respectively. Open circles represent experimental data, solid lines the total fits, and dashed lines the backgrounds. (d) Relative fitted Nb 3d component areas across the full temperature series (130–250 °C). Bars represent sample averages, with lighter shades identifying a second independently treated sample. Open circles indicate individual measurement areas, and error bars represent CasaXPS fitting uncertainties. Dashed lines connect condition averages with equal weight given to each sample. Numerical labels indicate the mean $Nb_2O_5$ contribution. All samples were treated with 50 $NbCl_5$ pulses followed by 25 $Al_2O_3$ ALD cycles.

Thermal reduction of the native oxide may also influence the surface chemistry prior to $NbCl_5$ exposure. Delheusy et al. [6] observed partial conversion of $Nb_2O_5$ to $NbO_2$ during vacuum annealing at 145 °C, and Prudnikava et al. [22] observed a gradual conversion of Nb(+V) to Nb(+IV) during vacuum baking at 200 °C. Zaidman et al. [25] measured thinning of the native oxide by 200 °C on both bare and $Al_2O_3$-capped Nb. If $NbCl_5$ etches $Nb_2O_5$ faster than niobium suboxides, thermal reduction could leave a surface enriched in suboxides that are harder to remove.

At 250 °C, the two protocols used thermalization times of 15 min and 1 h before $NbCl_5$ exposure and yielded broadly similar final chemical-state distributions (Figures 3c and 1e, respectively). The protocols also differed in the hold before passivation (0 versus 10 min) and in the venting procedure after ALD (immediate venting versus passive cooling to 40 °C before venting). The comparison therefore reflects differences in the full thermal history of the two protocols.

Under the conditions tested, 180 °C was the lowest temperature at which metallic Nb strongly dominated the Nb 3d spectrum. Because XPS was performed after $Al_2O_3$ passivation and air exposure, the fitted component areas reflect the combined effects of thermal reduction, chemical etching, and any subsequent reoxidation. The relative etch rates of $Nb_2O_5$, $NbO_2$, and NbO therefore remain unresolved.

These observations identify a favorable processing window at a substantially lower temperature than 250 °C. However, a favorable surface chemistry does not necessarily guarantee that the superconducting properties of the underlying film have been preserved. This question is addressed in the following section.

### 3.3. Impact of Surface Processing on Superconducting Properties

Native Nb oxide is a major source of microwave loss at low drive powers [8,9,14]. While suppressing the native pentoxide is expected to reduce dielectric losses associated with surface TLS, the thermal and chemical treatments involved may also affect the superconducting properties of the underlying Nb film. To assess these effects, we performed electrical transport measurements on samples from the same parent Nb film on sapphire, using the temperature series described in Section 3.2, $P(T$, $t_{\text{therm}} = 15$ min, $N_{\text{NbCl5}} = 50$, $t_{\text{purge}} = 10$ s, $t_{\text{hold}} = 0$, $N_{\text{Al2O3}} = 25$, “vent”). Figure 4 shows the normalized resistance–temperature curves, the superconducting transition temperature ($T_c$), and the residual resistivity ratio (RRR). Table S2 (Supporting Information) provides the corresponding transition widths and room-temperature resistivities.

For samples treated at 130 and 150 °C, $T_c$ remained approximately 9.17 K, close to 9.18 K for the untreated reference. It decreased to 9.00 K at 180 °C and 8.88 K at 200 °C, then fell to 7.39 K at 250 °C. The RRR remained close to or slightly above the untreated value of 6.27 at 130–150 °C and decreased to 5.62, 4.72, and 2.22 at 180, 200, and 250 °C, respectively. Room-temperature resistivity varied nonmonotonically from 22.29 to 27.18 µΩ·cm among the treated samples in the temperature series, compared with 19.03 µΩ·cm for the untreated film. The transition width remained approximately 0.03–0.06 K through 200 °C and increased to 0.17 K at 250 °C. The finite temperature sampling limits quantitative comparison of the narrowest transitions. Strikingly, despite the broadly similar Nb 3d chemical-state distributions obtained at 180 and 250 °C, the superconducting and normal-state transport properties differ substantially. The final surface chemistry alone is therefore insufficient to assess the suitability of the treatment for superconducting applications.

In a separate series at 250 °C, $T_c$ decreased from 8.23 to 7.21 K as the number of $NbCl_5$ pulses increased from 10 to 50. Increasing the pulse number also extended the total time spent at 250 °C, making it difficult to disentangle the effects of $NbCl_5$ exposure and thermal treatment (Supporting Information, Section S5 and Figure S7).

These results highlight a trade-off between native pentoxide suppression and preservation of the superconducting properties of Nb. Among the conditions tested, 180 °C offered the most favorable balance between these two objectives. It was the lowest temperature that yielded a strongly metal-dominated Nb 3d spectrum (Figure 3), while $T_c$ decreased by only 0.18 K relative to the untreated film.

A decrease in $T_c$ does not necessarily translate into increased microwave losses at millikelvin temperatures. Zheng et al. [13] reported a fourfold reduction in TLS losses in nitrogen-plasma-passivated Nb resonators despite a decrease in $T_c$ from 9.28 to 8.49 K. However, the microscopic mechanisms responsible for the degradation of superconducting properties may themselves introduce additional sources of microwave loss.

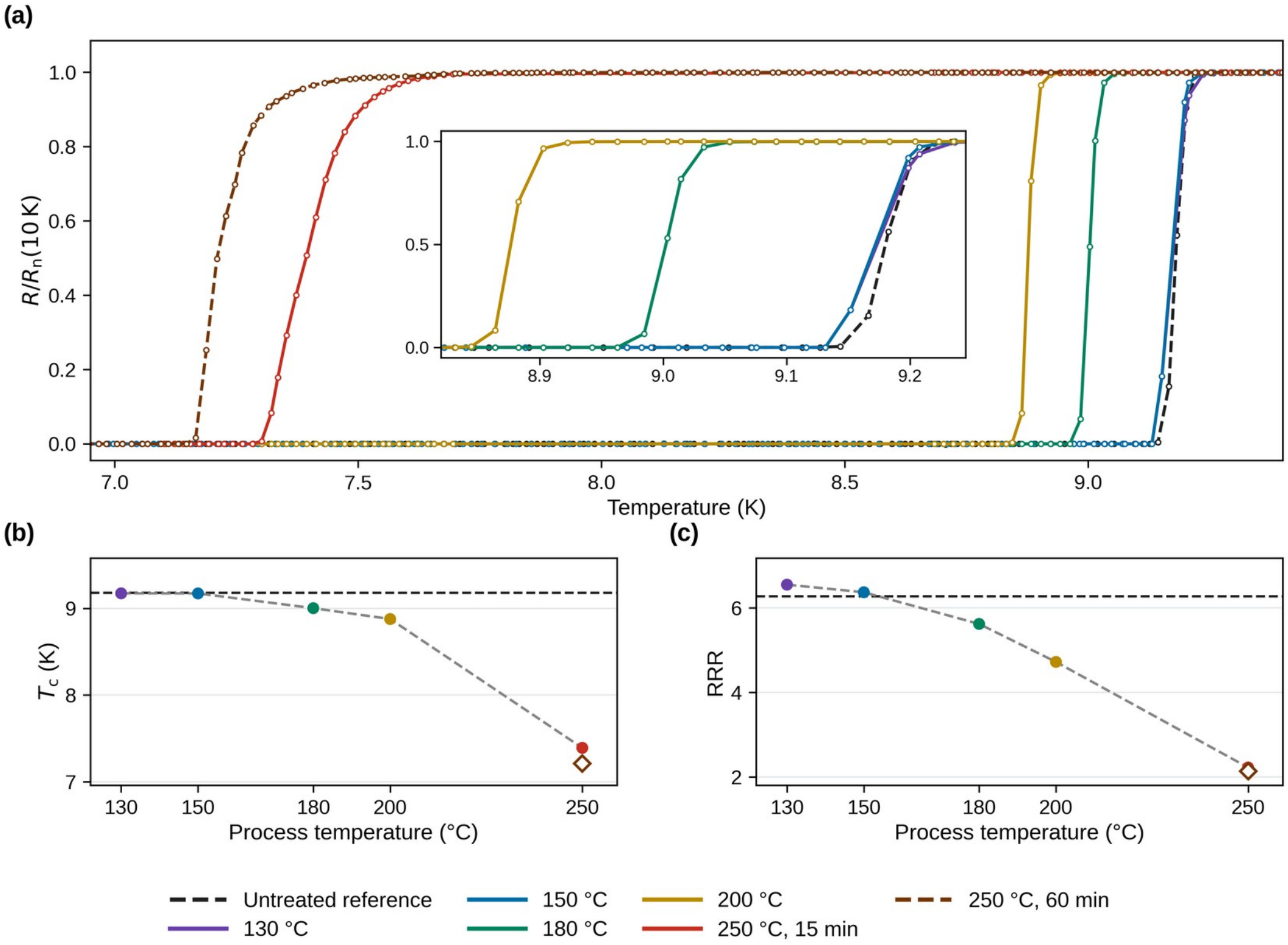

**Figure 4. Effect of processing temperature on the superconducting transition and electrical transport of 200 nm thick Nb films on sapphire.** Samples from the same parent wafer were treated either with process $P(T, t_{therm} = 15\text{ min}, N_{NbCl5} = 50, t_{purge} = 10\text{ s}, t_{hold} = 0, N_{Al2O3} = 25, \text{“vent”})$ or $P(T, t_{therm} = 60\text{ min}, N_{NbCl5} = 50, t_{purge} = 10\text{ s}, t_{hold} = 10\text{ min}, N_{Al2O3} = 25, \text{“cool”})$. (a) Resistance–temperature curves normalized to the normal-state resistance at 10 K. The inset shows an expanded view of the transitions near that of the untreated film. Open circles show measured data, and connecting lines aid visualization. (b) Superconducting transition temperature, $T_c$, determined at 50% of the normal-state resistance $R_n$. (c) Residual resistivity ratio, RRR = $R(300\text{ K})/R(10\text{ K})$. Colored circles in (b,c) correspond to the temperature series, with 15 min of thermalization, whereas open diamonds indicate the separate 250 °C protocol with 60 min of thermalization. Horizontal black dashed lines indicate the untreated reference, and gray dashed lines are guides to the eye. Transition widths and room-temperature resistivities are given in Table S2.

One mechanism of particular interest in this context is oxygen incorporation into the Nb lattice. Koch et al. established that oxygen in solid solution suppresses $T_c$ in Nb [26]. More recently, Liu et al. reported a decrease in $T_c$ and RRR, an increase in normal-state resistivity, and lattice expansion in Nb thin films subjected to oxygen-incorporating thermal treatments [27]. Beyond its effect on superconducting and electrical properties, interstitial oxygen can trap hydrogen atoms, whose tunneling between equivalent interstitial sites has been identified as a potential source of TLS losses in Nb by Abogoda et al. [28]. Limiting oxygen incorporation during surface processing may therefore be beneficial for both superconducting and millikelvin microwave performance.

Although the transport measurements alone cannot establish the extent or depth distribution of oxygen incorporation in the present films, the possible role of oxygen redistribution is examined below through complementary XRD and XPS depth-profiling measurements.

## 3.4. Lattice Expansion and Evidence for Subsurface Oxygen Enrichment

The pronounced degradation of superconducting properties at 250 °C, despite effective pentoxide suppression, raises an important question: does the treatment modify not only the surface oxide but also the underlying Nb lattice? We first compared the X-ray diffraction patterns from the temperature series with those of the untreated parent film to determine whether the transport changes were accompanied by changes in lattice spacing. The Nb 110 and Nb 220 reflections were measured out of plane, and the Nb $1\bar{1}0$ and Nb $2\bar{2}0$ reflections in plane (Figures 5 and 6).

Interplanar spacings were calculated from the peak angular positions using Bragg’s law and expressed as directional cubic-equivalent lattice parameters, $a_{OP}$ and $a_{IP}$ for the out-of-plane and in-plane directions, respectively, averaged over the two reflection orders in each geometry.

The out-of-plane lattice parameter $a_{OP}$ remained close to the untreated value of 3.3233 Å after processing at 130 and 150 °C (3.3232 and 3.3242 Å, respectively). It then increased progressively, reaching 3.3264 Å at 180 °C (+0.09%) and 3.3289 Å at 200 °C (+0.17%). The largest increase occurred at 250 °C, where both out-of-plane reflections shifted to lower diffraction angles and $a_{OP}$ reached 3.3487 Å (+0.76%) in the temperature series. Both protocols at 250 °C gave out-of-plane expansions of approximately 0.7–0.8%, with the small difference between them sensitive to peak fitting and angular-offset corrections. At 250 °C, the Nb 110 and Nb 220 rocking-curve widths were approximately 0.53° and 0.61°, respectively, compared with 0.60° and 0.68° for the untreated film. The lattice expansion was thus accompanied by a similar spread of crystallite orientations.

The in-plane lattice parameter $a_{IP}$ changed little from 130 to 200 °C, ranging from 3.2842 to 3.2861 Å compared with 3.2863 Å for the untreated film. At 250 °C, it increased to 3.2919 Å (+0.17%). Changes in lattice spacing can reflect both elastic deformation and changes in composition [29]. Interstitial oxygen can expand the Nb lattice [27] and may contribute to the observed shifts. The larger expansion along the surface normal is consistent with partial constraint of in-plane expansion by the sapphire substrate on which the Nb film was grown epitaxially. Notably, the largest lattice expansion occurs at the temperature where the most pronounced degradation of superconducting and electrical transport properties is observed, suggesting a possible link between structural modifications and the transport properties of the films.

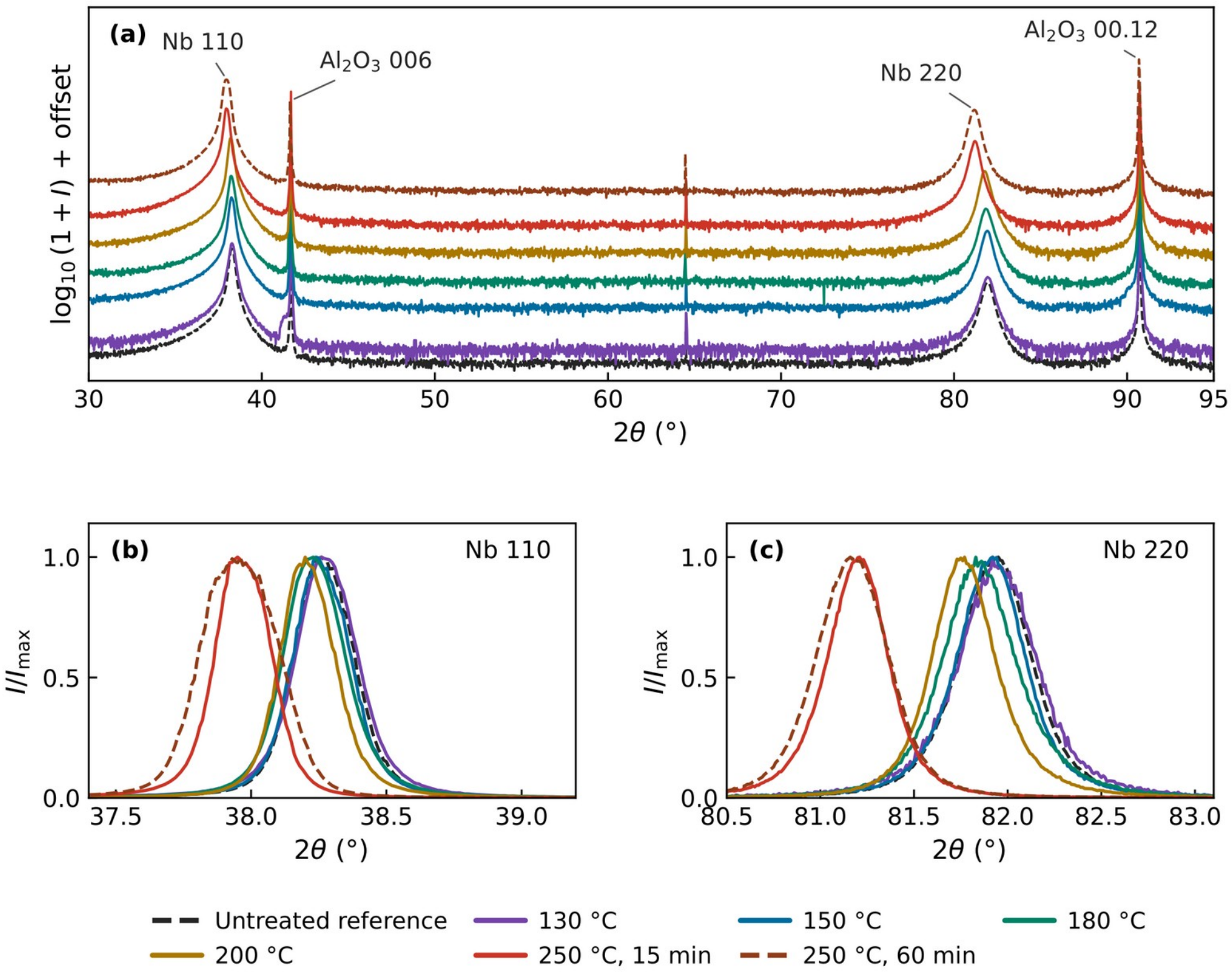

**Figure 5. Out-of-plane X-ray diffraction of Nb thin films after $NbCl_5$ treatment and $Al_2O_3$ passivation.** (a) $\theta$–$2\theta$ scans of the untreated reference and films processed at 130–250 °C, vertically offset for clarity. The 15 and 60 min labels indicate the thermalization times $t_{therm}$ before $NbCl_5$ exposure for the two protocols at 250 °C. (b,c) Enlarged views of the Nb 110 and Nb 220 reflections, respectively, with each peak normalized to its maximum intensity. Both reflections shift to lower $2\theta$ after processing at 250 °C, indicating larger out-of-plane interplanar spacings.

While lattice expansion provides indirect evidence of processing-induced modifications within the Nb film, it cannot establish their chemical origin. To examine this possibility, we compared XPS depth profiles of the untreated reference and a sample treated at 250 °C with 10 $NbCl_5$ pulses followed by 25 $Al_2O_3$ ALD cycles (Figure 7). In the untreated film, the oxygen signal fell to near-background levels after approximately 300 s of sputtering. In the treated film, oxygen remained at several percent through most of the Nb-rich region after the Al signal had fallen to near-background levels. The depth profiles therefore support oxygen enrichment at 250 °C.

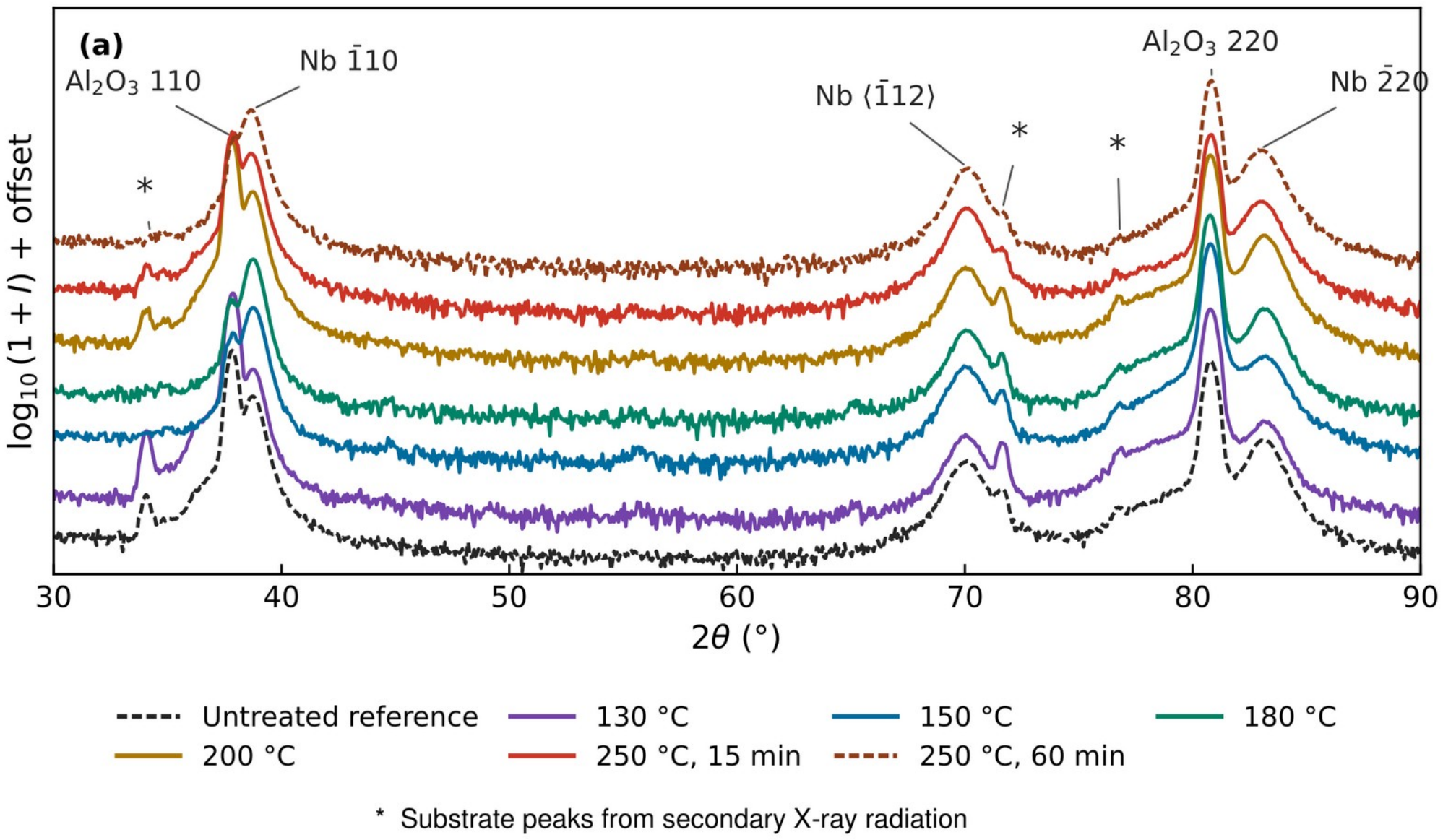

**Figure 6. In-plane grazing-incidence X-ray diffraction of Nb thin films after $NbCl_5$ treatment and $Al_2O_3$ passivation.** (a) In-plane $2\theta$ scans acquired along a sapphire *a*-axis-type azimuth for the untreated reference and films processed at 130–250 °C, vertically offset for clarity. The 15 and 60 min labels indicate the thermalization times before $NbCl_5$ exposure for the two protocols at 250 °C. Nb $\bar{1}10$ and Nb $\bar{2}20$ denote reflections aligned with the sapphire *a*-axis-type azimuth. Nb $\langle\bar{1}12\rangle$ denotes the family of Nb $\bar{1}12$ reflections centered at ±5.26° from that azimuth and arising from equivalent epitaxial orientations. The asterisks indicate substrate peaks produced by secondary X-ray radiation in the absence of a monochromator.

Together with the transport trends in Section 3.3, these results point to oxygen incorporation as a plausible contributor to the lattice expansion and transport degradation observed at 250 °C. Processing at 180–200 °C strongly suppressed the surface $Nb_2O_5$ contribution while producing smaller changes in lattice spacing, $T_c$, and RRR.

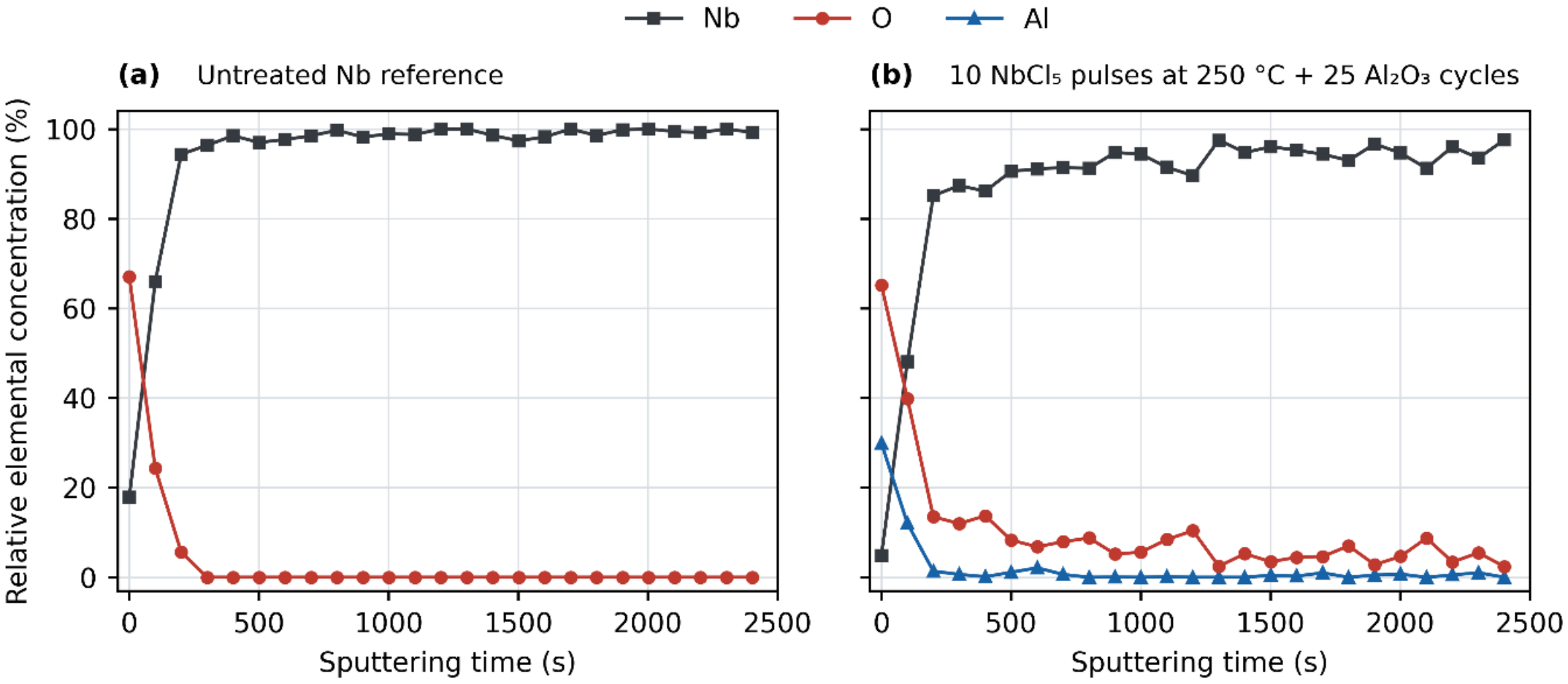

**Figure 7. XPS depth profiles of untreated and treated Nb thin films.** Relative elemental concentrations as a function of sputtering time for (a) the untreated Nb reference and (b) the film treated at 250 °C with 10 $NbCl_5$ pulses followed by 25 $Al_2O_3$ ALD cycles. The oxygen signal falls to near-background levels after approximately 300 s of sputtering in the untreated film. In the treated film, oxygen persists in the Nb-rich region after the Al signal falls to near-background levels.

## 4. CONCLUSIONS AND PERSPECTIVES

In this work, we show that $NbCl_5$ vapor treatment followed by in situ $Al_2O_3$ capping can strongly suppress the native $Nb_2O_5$ signal after air exposure while keeping the superconducting transition temperature close to that of the untreated Nb film. At 180 °C, 50 $NbCl_5$ pulses followed by 25 $Al_2O_3$ ALD cycles yielded a cap only about 2 nm thick and a metallic Nb contribution of about 80% of the fitted Nb 3d signal. The transition temperature decreased only from 9.18 to 9.00 K. At 250 °C, $T_c$ fell to 7.39 K, accompanied by greater lattice expansion and a lower residual resistivity ratio. Oxygen enrichment observed in a separate film treated at 250 °C suggests that oxygen incorporation may contribute to these changes. These results demonstrate that effective native oxide suppression alone is not sufficient to define an optimal surface treatment. Controlling the thermal budget and the chemical evolution of the underlying superconducting film is equally important.

The 180 °C process offers a promising route to controlling Nb interfaces in superconducting resonators and qubits. The extension of the approach to bulk Nb and Ta further highlights its potential for engineering interfaces in different superconducting materials. Here, we used $Al_2O_3$ as the capping layer, but the same sequence could be adapted to other materials that can be deposited in situ. This would allow direct comparisons of how different caps protect the treated Nb surface from reoxidation and affect millikelvin microwave loss. Quality factor measurements on Nb resonators in the single-photon regime will provide further insight into the potential of these engineered interfaces to mitigate TLS losses.

## ASSOCIATED CONTENT

**Supporting Information.** Sample preparation and full process sequence; XPS, XRR, XRD, and electrical transport methods and Nb 3d fitting constraints; effects of $Al_2O_3$ cap thickness and $N_2$ purge duration on residual chlorine and Nb(+V); residual gas analysis during $Al_2O_3$ deposition; extension of the treatment to bulk Nb and Ta; superconducting and electrical transport properties of the treated Nb films (PDF)

## AUTHOR INFORMATION

**Corresponding Author.** Yasmine Kalboussi. Email: Yasmine.kalboussi@cea.fr

### Author Contributions

H.L.-A.: Investigation, methodology, formal analysis, data curation, visualization, and writing – original draft.

P.A.: Resources and investigation.

D.V.: Resources, investigation, and writing – review & editing.

Y.Z.: Investigation, formal analysis, and writing – review & editing.

D.H.: Resources and investigation.

Y.K.: Conceptualization, methodology, investigation, formal analysis, validation, resources, supervision, project administration, funding acquisition, writing – original draft, and writing – review & editing.

### Notes

H.L.-A. and Y.K. are named inventors on a patent application filed by CEA related to this work. The remaining authors declare no competing financial interest.

## ACKNOWLEDGMENTS

This work was supported by the French National Research Agency (ANR) through the 2025 Jeunes Chercheuses et Jeunes Chercheurs (JCJC) program under the STEEL project (ANR-25-CE47-5047, https://doi.org/10.67599/ANR-25-CE47-5047).

# For Table of Contents Only

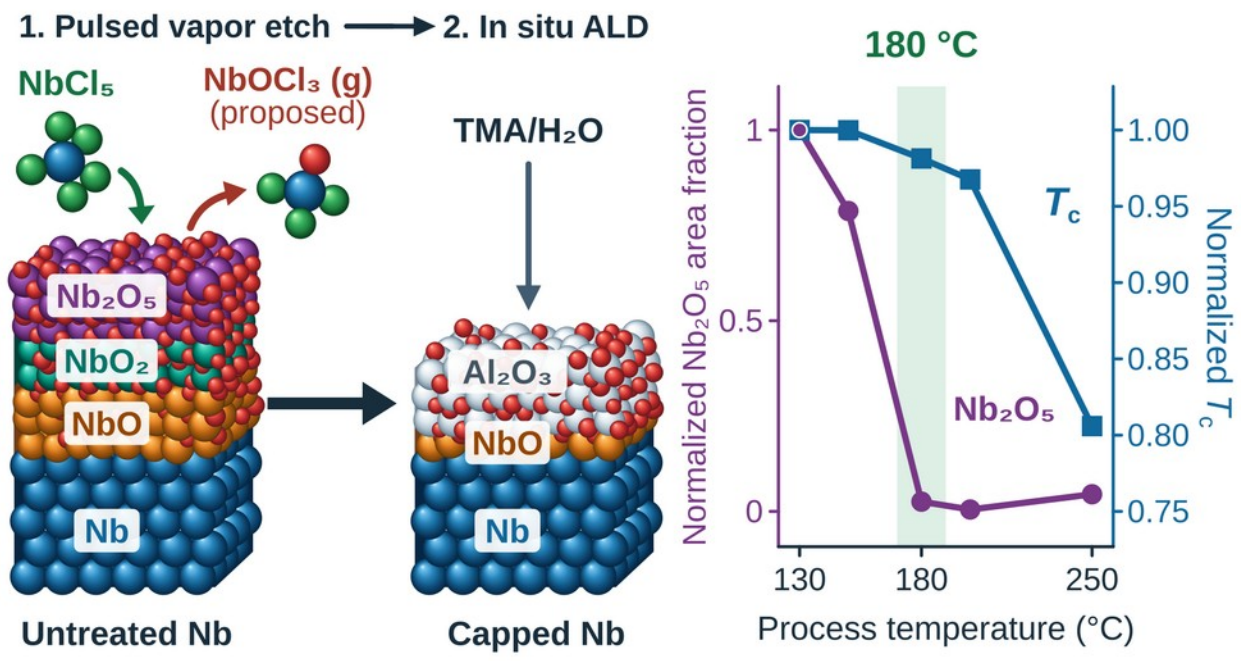

# Supporting Information

# $NbCl_5$-Mediated Native Oxide Etching and In Situ ALD Capping of Niobium Thin Films for Superconducting Quantum Devices

Hachem Lamrani-Alaoui[1], Patrick Abgrall[2], Denis Vion[2], Yunlin Zheng[3], David Hrabovsky[4] and Yasmine Kalboussi[1*]

[1]Université Paris-Saclay, CEA, Institut de Recherche sur les Lois Fondamentales de l’Univers (IRFU), 91191 Gif-sur-Yvette, France.

[2]Quantronics Group, Université Paris-Saclay, CEA, CNRS, Service de Physique de l’État Condensé (SPEC), UMR 3680, 91191 Gif-sur-Yvette Cedex, France.

[3]Sorbonne Université, CNRS, Institut des Nanosciences de Paris (INSP), UMR 7588, 75252 Paris Cedex 05, France.

[4]Plateforme de Mesures Physiques à Basses Températures (MPBT), Sorbonne Université, 75252 Paris Cedex 05, France.

*Corresponding author: Yasmine.kalboussi@cea.fr

## S1. Sample Preparation and Process Sequence

### S1.1. Sample Preparation

The sputtering chamber had a typical base pressure in the low $10^{-7}$ mbar range. Deposition was performed at room temperature in Ar at 12 µbar, using sputtering powers of 250–350 W and deposition rates of 0.8–1.0 nm $s^{-1}$. Before each deposition, the Nb target was pre-sputtered for 4–5 min to remove oxides from the target surface with a shutter closed to protect the sample. Under these deposition conditions, the as-deposited Nb film exhibited a compressive strain of approximately 0.43% along the in-plane direction probed by X-ray diffraction, relative to bulk Nb (3.3004 Å) [1].

The as-deposited wafers were spin-coated with a protective resist and diced into 1 cm × 1 cm coupons for treatment and characterization. Immediately before loading into the ALD reactor, the thin film coupons were ultrasonicated first in acetone and then in isopropanol for 20 min in each solvent to remove the resist. The coupons were then dried under a stream of $N_2$.

The bulk Nb samples were electropolished coupons of medium-grain niobium with millimeter-scale grains, a nominal residual resistivity ratio (RRR) of 300, and dimensions of 10 mm × 10 mm × 2 mm. Electropolishing was used to reproduce the surface finish of niobium superconducting radio-frequency (SRF) cavities, which are also being explored as long-lived quantum memories [2]. Bulk Ta coupons of the same dimensions were prepared from tantalum supplied by Neyco (nominal purity of 99.99%) and electropolished.

### S1.2. Process Sequence

All $NbCl_5$ treatments and subsequent $Al_2O_3$ depositions were performed in the same custom-built thermal atomic layer deposition (ALD) reactor without intermediate venting or air exposure. The reactor consisted of a resistively heated stainless-steel tube approximately 75 cm long and 5 cm in diameter, with an internal volume of approximately 1.5 L. Thermocouples positioned along the tube were used for temperature control. High-purity $N_2$ served as both the carrier and purge gas. $NbCl_5$ (STREM Chemicals, Inc., 99.99% purity) was delivered from a solid-precursor container that was held at 100 °C for 1 h before processing. Trimethylaluminum (TMA; STREM Chemicals, Inc., 98% purity) and $H_2O$ were supplied through separate precursor lines maintained at room temperature.

Each treatment is a programmed sequence consisting of five steps:

1. Heat the reactor to temperature $T$ (°C) and allow the samples to thermalize for $t_{\text{therm}}$ (min).
2. Repeat the $NbCl_5$ pulse (duration 0.50 s) and $N_2$ purge (duration $t_{\text{purge}}$ [s]) $N_{\text{NbCl5}}$ times.
3. Hold for $t_{\text{hold}}$ (min).
4. Repeat the TMA pulse (1.50 s), $N_2$ purge (20 s), $H_2O$ pulse (1.50 s), and $N_2$ purge (20 s) $N_{\text{Al2O3}}$ times.
5. After the final ALD cycle, either vent the reactor immediately or allow it to cool passively to 40 °C before venting. The venting procedure used for each series is specified in the relevant section of the main text or Supporting Information.

Each treatment is denoted by the following notation involving only the parameters that were varied:

$P(T, t_{\text{therm}}, N_{\text{NbCl5}}, t_{\text{purge}}, t_{\text{hold}}, N_{\text{Al2O3}}$, “cool” or “vent”)

Gas-phase species were monitored using a differentially pumped residual gas analyzer (RGA) connected to the reaction chamber through a 30 µm sampling orifice. The pressure in the RGA chamber during operation was approximately $2 \times 10^{-7}$ mbar. Selected-ion monitoring at $m/z$ = 16, 18, 57, and 36 was used to track $CH_4$, $H_2O$, TMA (via its characteristic $Al(CH_3)_2^+$ fragment ion), and HCl, respectively.

## S2. Characterization Methods and Fitting Parameters

### S2.1. X-ray Photoelectron Spectroscopy (XPS)

The chemical states of Nb and the presence of residual chlorine were investigated ex situ using a KAlpha+ X-ray photoelectron spectrometer (Thermo Fisher Scientific) equipped with a monochromated Al Kα X-ray source (1486.6 eV). Typically, samples were exposed to air for several days after processing, before XPS measurements. For capped samples, spectra were acquired through the $Al_2O_3$ overlayer. High-resolution spectra were acquired at a pass energy of 10 eV with an X-ray spot diameter of 400 µm. Binding energies were referenced to the adventitious carbon C 1s peak at 284.8 eV.

High-resolution Nb 3d spectra were fitted in CasaXPS [3] using the same fitting model for all samples, as illustrated in Figure 1 of the main text. The fitted components were assigned to metallic Nb, NbO, $NbO_2$, and $Nb_2O_5$. Each chemical state was represented by a constrained spin–orbit doublet with a splitting of 2.72 eV and a $3d_{3/2}$:$3d_{5/2}$ area ratio of 2:3. An asymmetric line shape was used for metallic Nb and symmetric Gaussian–Lorentzian line shapes were used for the oxides. A Shirley-type background was used in the fits. The Cl 2p region lies just below the Nb 3d region in binding energy and was included in the same acquisition window. The fitting constraints are listed in Table S1.

XPS depth profiling was performed using 500 eV $Ar^+$ ions with a raster size of $2 \times 2$ $mm^2$. Spectra were acquired at 25 successive levels, including the initial surface, with 100 s of sputtering between consecutive acquisitions and a 10 s delay after each sputtering step. Since the sputtering rate depends on the material, depth profiles are presented as a function of cumulative sputtering time.

The relative contributions of the Nb chemical states were calculated by normalizing their fitted Nb 3d peak areas to the total fitted Nb 3d area. The relative chlorine fraction, Cl/(Nb + Cl), was calculated from the integrated areas of the complete Nb 3d and Cl 2p doublets, corrected using Scofield sensitivity factors of 8.21 and 2.285, respectively. This fraction expresses chlorine as a percentage of the combined Nb and Cl content.

**Table S1. Components and constraints used in the Nb 3d fits**

| Component | Nb $3d_{5/2}$ BE range (eV) | Line shape and width constraints |
| --- | --- | --- |
| $Nb^0$ | 200.8–202.5 | Asymmetric A(0.38,0.6,10)GL(10) line shape;<br>FWHM bounds: 0.1–0.9 eV ($3d_{5/2}$) and 0.1–1.2 eV ($3d_{3/2}$). |
| NbO | 202.6–203.9 | GL(30); equal FWHM within the doublet, with a 0.8–1.5 eV fitting range. |
| $NbO_2$ | 205.2–206.0 | GL(30); equal FWHM within the doublet, with a 0.8–1.5 eV fitting range. |
| $Nb_2O_5$ | 206.5–207.8 | GL(30); equal FWHM within the doublet, with a 0.8–1.5 eV fitting range. |

For bulk Ta samples, high-resolution Ta 4f spectra were fitted with three spin–orbit doublets assigned to metallic Ta, $Ta_2O_5$, and a combined suboxide contribution denoted $TaO_x$. The binding energy of the Ta $4f_{7/2}$ component was constrained to 19.9–20.8 eV for metallic Ta, 25.2–26.1 eV for $Ta_2O_5$, and 21.0–24.3 eV for $TaO_x$. The spin–orbit splitting was fixed at 1.91 eV for each doublet. An asymmetric A(0.38,0.7,10)GL(10) line shape was used for metallic Ta, and a GL(30) line shape was used for each oxide contribution.

## S2.2. X-ray Reflectivity (XRR)

XRR measurements were performed using a five-circle diffractometer (Rigaku SmartLab) equipped with a rotating-anode Cu $K\alpha$ X-ray source. Cu $K\alpha_1$ radiation was selected using a channel-cut Ge(220) monochromator with two reflections. The thickness, density, and roughness of ALD-grown $Al_2O_3$ films on untreated and $NbCl_5$-treated Nb surfaces were determined by fitting the reflectivity curves using X’Pert Reflectivity software with a multilayer model that included the substrate, the Nb film, a native or interfacial oxide layer, and the $Al_2O_3$ overlayer. The apparent average $Al_2O_3$ growth per cycle was calculated by dividing the fitted $Al_2O_3$ thickness by the number of ALD cycles $N_{Al2O3}$.

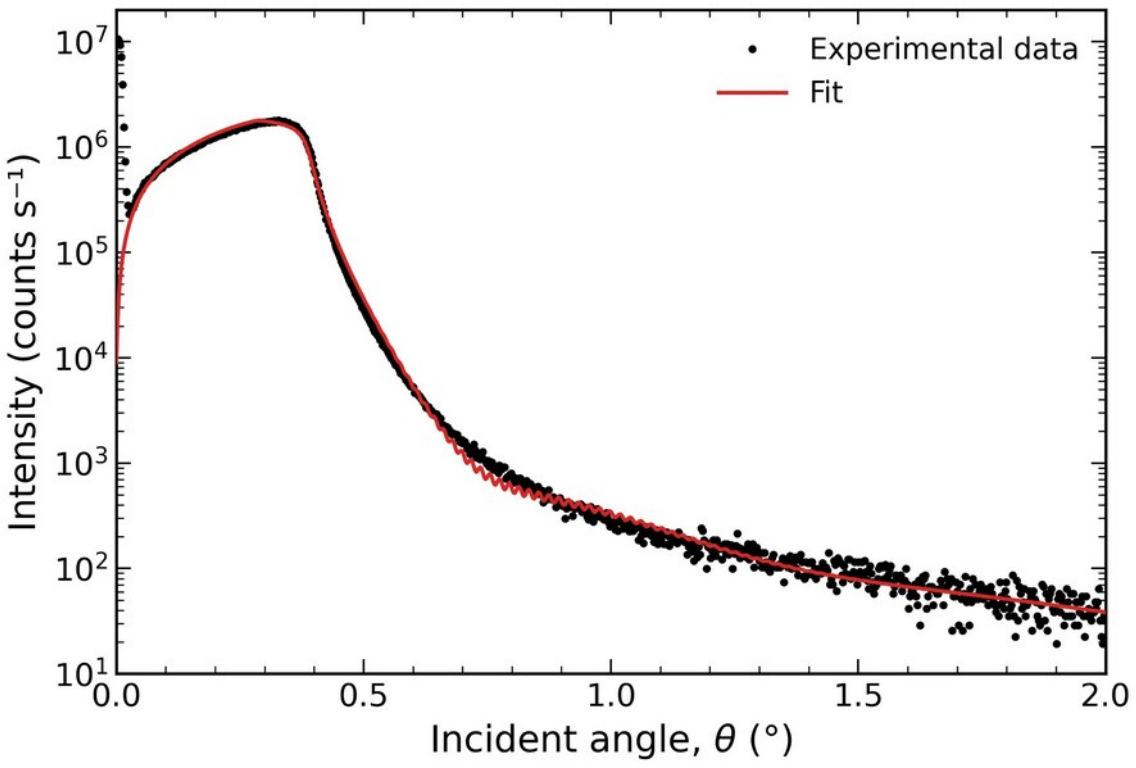

**Figure S1. XRR curve and multilayer fit of a Nb film treated at 180 °C with 50 $NbCl_5$ pulses and 25 $Al_2O_3$ ALD cycles.** The fitted $Al_2O_3$ thickness was 1.85 nm (0.74 Å/cycle).

## S2.3. X-ray Diffraction (XRD)

XRD measurements were performed using the same Rigaku SmartLab diffractometer as for XRR. Out-of-plane $\theta$–$2\theta$ scans were acquired to record the Nb 110 and Nb 220 reflections, and rocking curves were recorded for both reflections. In-plane diffraction measurements were performed at a grazing incidence angle of 0.5° without a monochromator to increase the count rate. Scans along a sapphire *a*-axis-type azimuth probed the Nb $1\bar{1}0$ and Nb $2\bar{2}0$ reflections, enabling comparison of lattice changes along the out-of-plane and in-plane directions. All films were measured using the same acquisition geometries and compared with an untreated reference from the same deposition batch. For each direction, the lattice parameters calculated from the first- and second-order reflections were averaged. Relative changes in the averaged lattice parameter were calculated with respect to the corresponding value for the untreated reference.

## S2.4. Electrical Transport

Resistance was measured as a function of temperature on Nb thin-film samples at the low-temperature physical measurements platform (MPBT, Sorbonne University). The superconducting transition temperature, $T_c$, was defined as the temperature at which the resistance reached 50% of its normal-state value just above the transition. The transition width, $\Delta T_c$, was defined as the temperature difference between the 90% and 10% resistance criteria, using the same normal-state value. The residual resistivity ratio was defined as RRR = $R(300\ \mathrm{K})/R(10\ \mathrm{K})$. The room-temperature resistivity was calculated as $\rho(300\ \mathrm{K}) = R_s(300\ \mathrm{K}) \times d$, where $R_s(300\ \mathrm{K})$ is the room-temperature sheet resistance and $d$ is the measured Nb film thickness.

## S3. Residual Chlorine, $Al_2O_3$ Capping, and Purge Duration

### S3.1. Effect of the $Al_2O_3$ Cap on Residual Chlorine and Nb(+V)

To assess the effect of the $Al_2O_3$ cap at high $NbCl_5$ exposure, we used process $P$($T$ = 250 °C, $t_{\mathrm{therm}}$ = 1 h, $N_{\mathrm{NbCl5}}$ = 300, $t_{\mathrm{purge}}$ = 10 s, $t_{\mathrm{hold}}$ = 10 min, $N_{\mathrm{Al2O3}}$, “cool”) and compared three $Al_2O_3$ cap conditions, $N_{\mathrm{Al2O3}}$ = 0, 25, and 50 (Figure S2). The corresponding metallic fractions of the fitted Nb 3d signal increased from 24.01% to 40.66% and 76.01%. The corresponding Nb(+V) contributions decreased from 43.46% to 31.38% and then to 1.43 ± 4.47%, which is equal to zero within the fitting uncertainty. The sensitivity-factor-corrected Cl fraction, normalized to Nb + Cl, was 4.34% in the uncapped sample and 3.70% after 25 cycles. After 50 ALD cycles, no distinct Cl 2p signal was resolved.

At lower $NbCl_5$ pulse numbers, the fitted $Nb_2O_5$ contribution remained low after 25 $Al_2O_3$ ALD cycles and subsequent air exposure, suggesting that the cap grown in 25 cycles was thick enough to limit reoxidation under these conditions. After 300 $NbCl_5$ pulses, however, a substantial Nb(+V) contribution remained after the same passivation sequence. The suppression of this contribution after 50 ALD cycles raises the question of whether residual chlorine-containing species affect the initial nucleation and growth of $Al_2O_3$, potentially compromising the effectiveness of the passivation layer at lower cycle numbers.

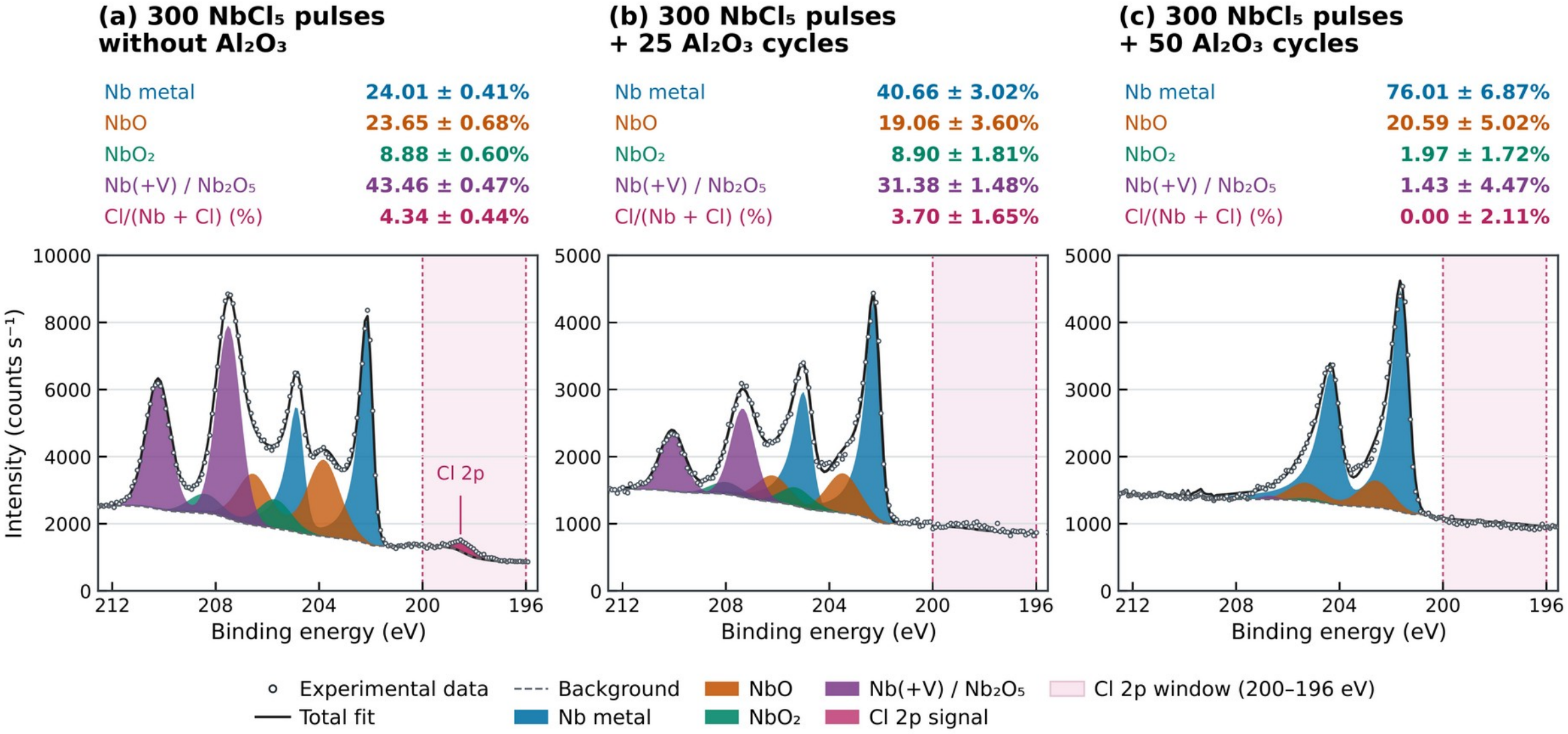

**Figure S2. Effect of $Al_2O_3$ passivation on the Nb 3d and Cl 2p XPS spectra of Nb treated with 300 $NbCl_5$ pulses.** The samples were (a) left uncapped or capped with (b) 25 or (c) 50 $Al_2O_3$ ALD cycles at 250 °C. Open circles represent the measured spectra, solid black lines show the total Nb 3d fits, and dashed gray lines indicate the fitted backgrounds. The colored components correspond to metallic Nb (blue), NbO (orange), $NbO_2$ (green), and Nb(+V) (purple). The pink-shaded region marks the Cl 2p binding-energy window, and the magenta feature highlights the Cl 2p signal in the uncapped sample. The values above each spectrum are given with their CasaXPS fitting uncertainties.

To investigate possible reactions involving residual chlorine during $Al_2O_3$ deposition, we monitored the gaseous reaction products by residual gas analysis (RGA). During $Al_2O_3$ ALD following the 300-pulse treatment, the signal at $m/z = 36$, assigned to HCl, increased during each $H_2O$ pulse, as monitored at $m/z = 18$ (Figure S3). The timing is consistent with the release of residual chlorine as HCl during water exposure.

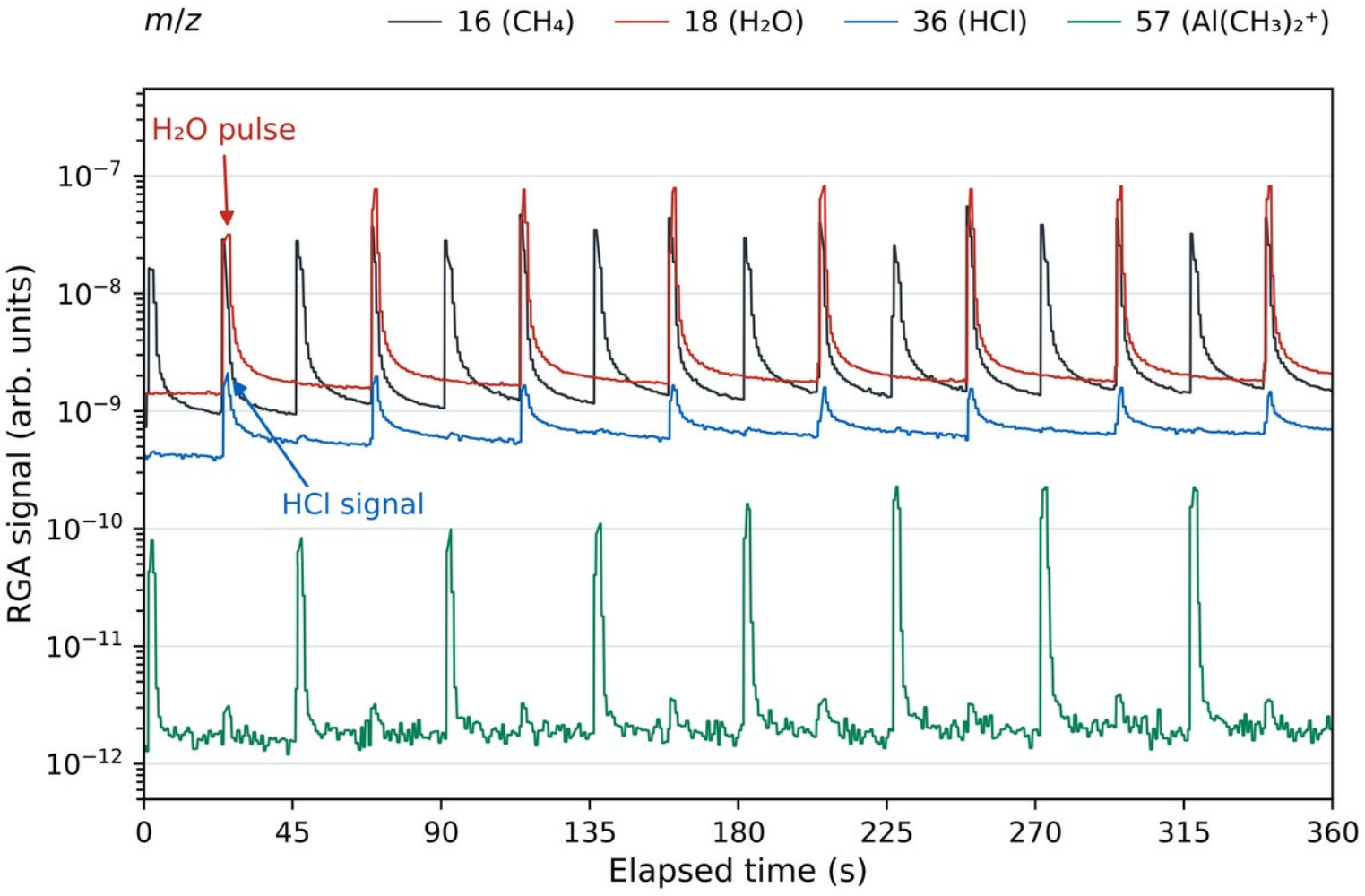

**Figure S3. RGA signals recorded during $Al_2O_3$ deposition following a 300-pulse $NbCl_5$ treatment at 250 °C.** The signal at $m/z = 36$, attributed to HCl, increases during the $H_2O$ pulses marked by the signal at $m/z = 18$.

One possible pathway is the hydrolytic replacement of surface Nb–Cl groups by Nb–OH groups (Equation S1). Matero et al. [4] observed DCl evolution during $D_2O$ exposure in $TiCl_4$-based ALD, providing a precedent for this type of ligand exchange. The resulting Nb–OH groups could subsequently react with trimethylaluminum (TMA) to form interfacial Nb–O–Al bonds (Equation S2), consistent with the role of surface hydroxyl groups in TMA/$H_2O$ ALD described by Puurunen [5].

$$\text{Nb–Cl}_{\text{surf}} + \text{H}_2\text{O(g)} \rightarrow \text{Nb–OH}_{\text{surf}} + \text{HCl(g)} \tag{S1}$$

$$\text{Nb–OH}_{\text{surf}} + \text{Al(CH}_3)_3\text{(g)} \rightarrow [\text{Nb–O–Al(CH}_3)_2]_{\text{surf}} + \text{CH}_4\text{(g)} \tag{S2}$$

Knapas et al. [6] considered solid $NbO_2Cl$ as a possible product of $Nb_2O_5$ etching. If present at the interface, $NbO_2Cl$ could also react with $H_2O$ to form $Nb_2O_5$ and release HCl (Equation S3).

$$2\ \text{NbO}_2\text{Cl(s)} + \text{H}_2\text{O(g)} \rightarrow \text{Nb}_2\text{O}_5\text{(s)} + 2\ \text{HCl(g)} \tag{S3}$$

Both hydrolysis pathways could account for the observed HCl response. Reactions with residual chlorine-containing species may also modify the density and nature of surface sites available for TMA adsorption, potentially affecting the initial nucleation and growth of $Al_2O_3$. Incomplete surface coverage after 25 ALD cycles could consequently allow partial reoxidation upon air exposure, whereas additional ALD cycles may improve the continuity of the passivation layer. Under the conditions tested, lower $NbCl_5$ pulse numbers therefore offer a practical advantage. They suppress the pentoxide signal while limiting residual chlorine and allowing effective passivation with 25 $Al_2O_3$ ALD cycles.

## S3.2. Effect of $N_2$ Purge Duration

The detection of residual chlorine at 100 $NbCl_5$ pulses and above prompted us to investigate whether a longer purge could reduce chlorine retention at a fixed exposure of 100 pulses. Two Nb thin-film samples were treated with 100 $NbCl_5$ pulses at 250 °C, using a 10 or 60 s $N_2$ purge after each pulse, followed by 25 $Al_2O_3$ ALD cycles (Figure S4). The $NbCl_5$ pulse duration was 0.50 s for both samples.

Extending the purge from 10 to 60 s decreased the Cl/(Nb + Cl) fraction from 26.07 ± 1.09% to 1.24 ± 1.66% and the Nb(+V) contribution from 32.80 ± 1.35% to 2.00 ± 0.94%, while the NbO contribution increased from 6.92 ± 1.63% to 42.27 ± 1.05% (Figure S4).

These observations are consistent with more effective removal of unreacted $NbCl_5$ and volatile reaction products such as $NbOCl_3$ between pulses. The simultaneous decrease in the Cl and Nb(+V) signals suggests that the elevated Nb(+V) contribution observed with the shorter purge is at least partly associated with chlorine retention during $NbCl_5$ treatment. As discussed in Section S3.1, residual chlorine-containing species may persist at the interface, undergo hydrolysis during $Al_2O_3$ deposition, or interfere with the initial growth of the passivation layer, potentially facilitating subsequent reoxidation upon air exposure.

The additional thermal exposure associated with the longer purge must also be considered. Extending the purge from 10 to 60 s added 83 min and 20 s over 100 pulses. Heating at 250 °C can partially reduce the native Nb oxide, decreasing the Nb(+V) contribution and increasing the relative contribution of suboxides. Thermal reduction may therefore account for part of the decrease in Nb(+V) observed with the longer purge. Because prolonged heating can degrade the superconducting properties of Nb films, as discussed in Section 3.3 of the main text, we limited thermal exposure in the subsequent Nb temperature series by using fewer $NbCl_5$ pulses and shorter purges (50 pulses with a 10 s purge after each pulse).

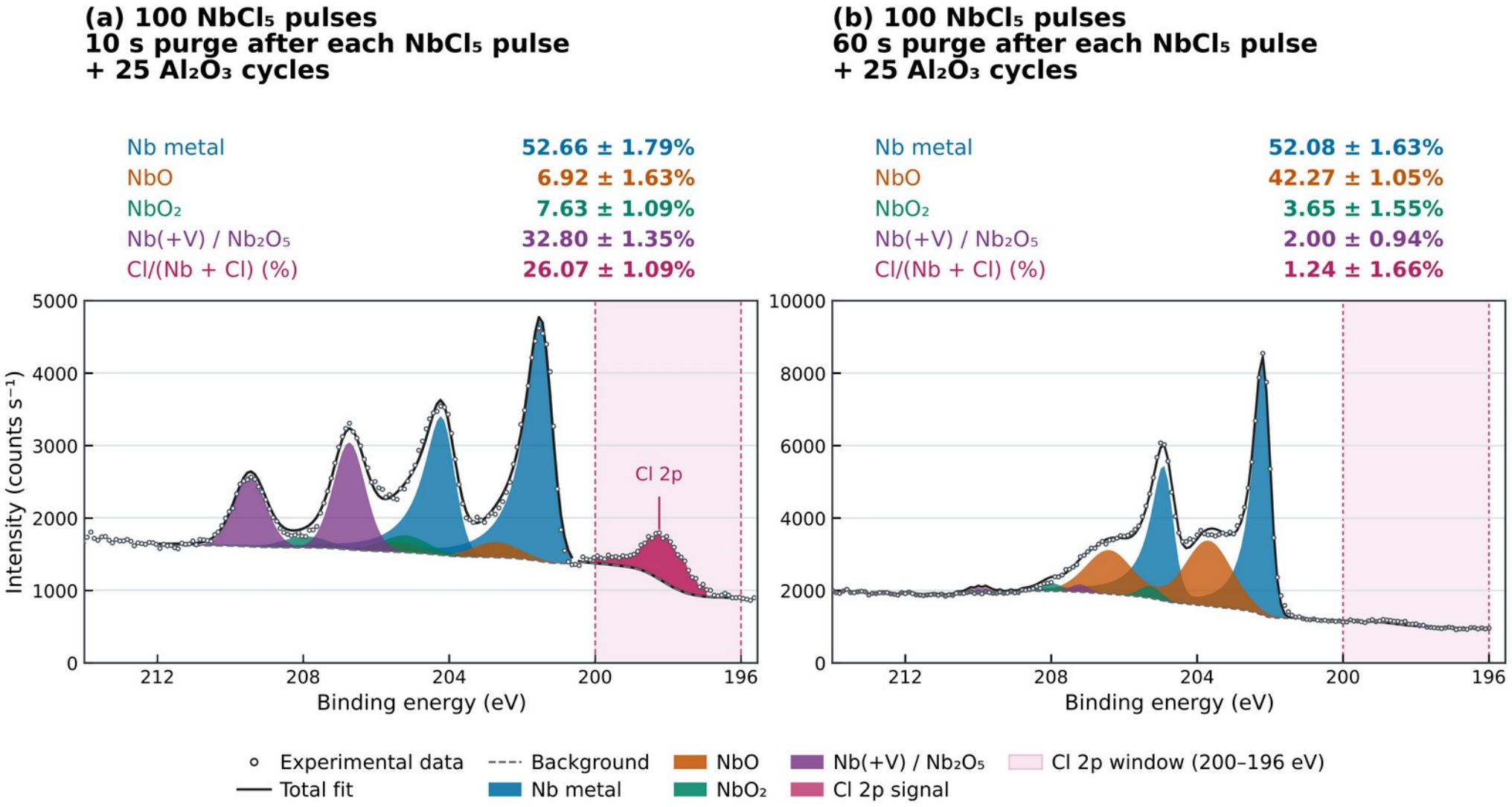

**Figure S4. Effect of purge duration on the Nb 3d and Cl 2p XPS spectra.** Nb thin films were treated at 250 °C with 100 $NbCl_5$ pulses using a purge of (a) 10 s or (b) 60 s after each pulse, followed by 25 $Al_2O_3$ ALD cycles. Open circles represent the measured spectra, solid black lines show the Nb 3d fits, and dashed gray lines indicate the background. The shaded areas in the Nb 3d region represent the fitted contributions from metallic Nb, NbO, $NbO_2$, and Nb(+V). The pink-shaded region marks the Cl 2p binding-energy window, and the magenta feature highlights the Cl 2p signal in panel (a). The values above each spectrum are given with their CasaXPS fitting uncertainties.

## S4. Extension of the $NbCl_5$ Treatment to Bulk Superconductors

### S4.1. Native Oxide Removal and In Situ $Al_2O_3$ Capping of Bulk Nb

Controlling the native oxide on bulk Nb is relevant to both superconducting radio-frequency (SRF) cavities for particle accelerators and high-Q three-dimensional resonators for quantum applications [2,7]. The electropolished bulk Nb samples consisted of a polycrystalline material with millimeter-scale grains. The sputtered Nb films were epitaxial on sapphire, with characteristic grain dimensions of approximately 50 nm and a higher grain-boundary density. To test whether the process could also suppress the native oxide on this coarser-grained material, we treated the bulk samples alongside the films at 250 °C using 10–500 $NbCl_5$ pulses followed by 25 in situ $Al_2O_3$ ALD cycles (Figure S5).

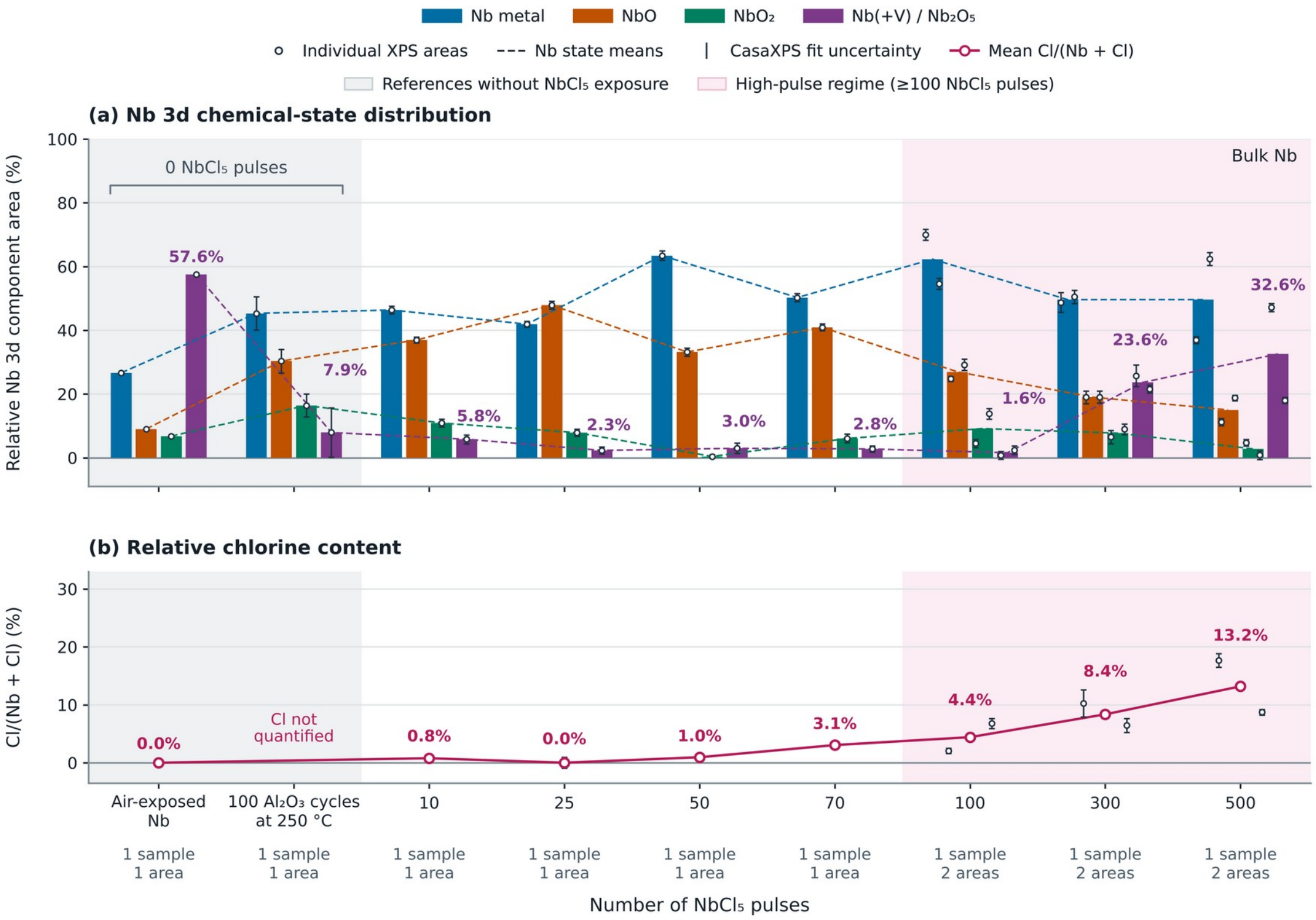

**Figure S5. Effect of $NbCl_5$ pulse number on the surface chemistry of electropolished bulk Nb.** Samples were treated at 250 °C with 10–500 $NbCl_5$ pulses and capped in situ with 25 $Al_2O_3$ ALD cycles. Previously reported data for air-exposed Nb and Nb capped with 100 $Al_2O_3$ ALD cycles at 250 °C are included as references without $NbCl_5$ exposure [8]. (a) Fitted contributions of metallic Nb, NbO, $NbO_2$, and Nb(+V), expressed as percentages of the total fitted Nb 3d area. Bars represent the mean values for each condition. Dashed lines connect the mean values for each chemical state. Purple labels give the mean Nb(+V) contribution. (b) Relative chlorine content, expressed as the sensitivity-corrected Cl/(Nb + Cl) fraction. Magenta labels give the mean chlorine fractions, which are connected by a solid line. Chlorine was not quantified for the 100-cycle reference because no distinct Cl 2p peak was resolved. In both panels, open circles represent individual XPS measurement areas and error bars indicate CasaXPS fit uncertainties. The number of samples and measurement areas is indicated below each condition.

The bulk Nb samples showed the same overall trend as the thin films. The fitted Nb(+V) contribution fell from 57.6% in the air-exposed reference to 2.3% after 25 pulses. At 50 pulses, metallic Nb accounted for 63.4% of the fitted Nb 3d area. Residual chlorine became appreciable at a lower pulse number on bulk Nb than on the films (70 and 100 pulses, respectively). At higher pulse numbers, both the relative Cl fraction and the fitted Nb(+V) contribution increased on bulk Nb, consistent with a possible contribution from niobium oxychlorides.

The bulk samples showed greater spatial variability than the films, particularly at high pulse numbers. After 500 pulses, for example, the metallic Nb fraction ranged from approximately 36.9% to 62.4% across the two areas measured. The 400 µm XPS spot was smaller than the millimeter-scale grains, so measurements at different locations could probe grains with different crystallographic orientations. The reported dependence of oxide thickness and structure on Nb crystal orientation [9,10] offers a possible explanation for part of the observed variability.

## S4.2. Native Oxide Removal and In Situ $Al_2O_3$ Capping of Bulk Ta

Tantalum has enabled long relaxation times in superconducting transmons [11], and two-level systems (TLS) in its native oxide can contribute to microwave loss at the low drive powers relevant to qubit operation [12]. Ojala et al. demonstrated gas-phase pulsed etching of ALD-grown $Ta_2O_5$ using $NbCl_5$ [13]. Here, we applied $NbCl_5$ to the native oxide on electropolished bulk Ta and added immediate in situ $Al_2O_3$ passivation to limit oxide regrowth upon air exposure.

Six bulk Ta samples were exposed to $NbCl_5$ at 250 °C and subsequently capped in situ with 25 $Al_2O_3$ ALD cycles. The purge after each $NbCl_5$ pulse lasted 10 s, except for two treatments that used a 60 s purge. The Ta 4f spectra (Figure S6a–f) were fitted using the three-doublet model described in Section S2.1. The doublets were assigned to metallic Ta, $Ta_2O_5$, and a combined suboxide contribution denoted $TaO_x$.

Between 10 and 50 pulses, the fitted $Ta_2O_5$ fraction decreased as the metallic Ta and $TaO_x$ fractions increased (Figure S6g). The $Ta_2O_5$ fraction rose again at 70 pulses with the 10 s purge. At the same pulse number, extending the purge to 60 s reduced the $Ta_2O_5$ fraction from 40.76% to 14.57%. After 100 pulses with a 60 s purge, $Ta_2O_5$ accounted for approximately 9% of the fitted Ta 4f area. The 70-pulse comparison is consistent with the higher etch per cycle reported by Ojala et al. [13] for ALD-grown $Ta_2O_5$ at longer purge times. They attributed this trend to more effective removal of volatile reaction products and proposed the overall reaction in Equation S4.

$$Ta_2O_5(s) + 5\ NbCl_5(g) \rightarrow 2\ TaCl_5(g) + 5\ NbOCl_3(g) \tag{S4}$$

The $Ta_2O_5$ contribution remained low after air exposure, suggesting that the $Al_2O_3$ cap was effective in limiting oxide regrowth.

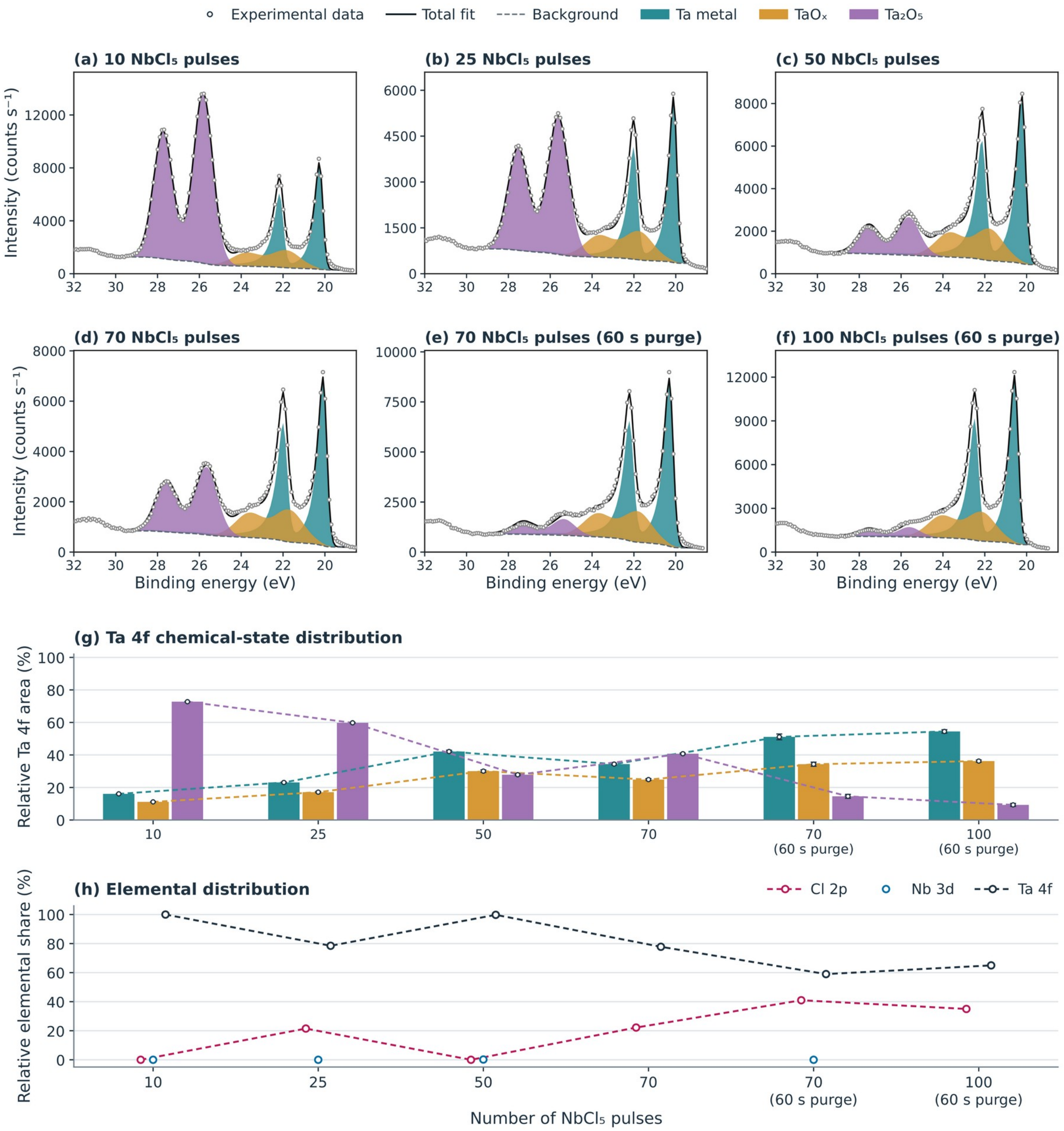

**Figure S6. Effect of $NbCl_5$ pulse number and purge duration on the surface chemistry of bulk Ta.** (a–f) Ta 4f XPS spectra acquired after treatment at 250 °C followed by 25 $Al_2O_3$ ALD cycles. The purge duration was 10 s in (a–d) and 60 s in (e,f). Open circles represent experimental data, solid lines the total fits, and dashed lines the backgrounds. (g) Relative chemical-state contributions normalized to the total fitted Ta 4f area. Error bars indicate CasaXPS fitting uncertainties. (h) Relative elemental shares derived from Cl 2p, Nb 3d, and Ta 4f quantification. Missing Nb 3d values are omitted. Each condition corresponds to one sample. Dashed lines in (g,h) are guides to the eye.

Residual Cl was detected under several conditions, including both treatments with a 60 s purge (Figure S6h). The fits returned no positive Cl contribution after 10 or 50 $NbCl_5$ pulses. At 70 pulses, extending the purge increased the relative Cl fraction from approximately 22% to 41%, even as the $Ta_2O_5$ fraction decreased. The elemental fractions are normalized to Ta + Nb + Cl, and the Nb fraction remained below 0.2% wherever it was quantified. Ojala et al. likewise reported residual Cl qualitatively and detected no residual Nb [13]. The combined etch-and-cap sequence therefore provides a starting point for suppressing the native pentoxide on bulk Ta after air exposure, with chlorine retention as the main target for further optimization. Interestingly, the effect of prolonged purging on chlorine retention differs from that observed on Nb thin films, suggesting that optimization of the process remains material-dependent.

## S5. Electrical Transport and Superconducting Properties of Nb Thin Films

Table S2 summarizes the transport properties of the temperature series discussed in Section 3.3 of the main text, together with those of the 250 °C sample treated with the longer protocol.

**Table S2. Superconducting and electrical transport properties of Nb films after $NbCl_5$ treatment and in situ $Al_2O_3$ capping.**

| Process temperature (°C) | Thermalization time (min) | $T_c$ (K) | $\Delta T_c$ (K) | RRR | $\rho$(300 K) ($\mu\Omega \cdot cm$) |
|---|---|---|---|---|---|
| Untreated reference | — | 9.180 | 0.043 | 6.27 | 19.03 |
| 130 | 15 | 9.173 | 0.060 | 6.55 | 25.73 |
| 150 | 15 | 9.172 | 0.055 | 6.37 | 22.65 |
| 180 | 15 | 9.002 | 0.038 | 5.62 | 24.46 |
| 200 | 15 | 8.877 | 0.033 | 4.72 | 22.29 |
| 250 | 15 | 7.391 | 0.172 | 2.22 | 27.18 |
| 250 (longer protocol)[a] | 60 | 7.209 | 0.129 | 2.13 | 24.46 |

[a] The longer protocol corresponds to the 50-pulse sample in the 250 °C pulse-number series. It used 60 min of thermalization, 10 s purges, a 10 min hold before 25 $Al_2O_3$ ALD cycles, and passive cooling to 40 °C before venting. $T_c$ is the 50% resistance criterion, and $\Delta T_c$ is the interval between the 10% and 90% resistance criteria.

### S5.1. Effect of $NbCl_5$ Pulse Number at 250 °C

To examine how $NbCl_5$ pulse number at a fixed temperature affects electrical transport, we measured the Nb films treated with 10, 25, and 50 pulses at 250 °C from the pulse-number series described in Section 3.1 of the main text. Despite substantial pentoxide suppression across these conditions (see Figure 1c–e of the main text), the $T_c$ decreased from 8.23 to 8.02 and 7.21 K, respectively, while the RRR decreased from 2.98 to 2.81 and 2.13 as the pulse number increased from 10 to 25 and 50 (see Figure S7).

The marked decreases in $T_c$ and RRR for treatments at 250 °C, together with the broadly similar Nb 3d spectra, suggest that the treatment affected the Nb film beneath the surface. The native oxide can act as a barrier to impurity uptake. Etching it with $NbCl_5$ may facilitate the uptake of species at the exposed Nb surface and their subsequent diffusion into the film. Increasing the pulse count from 10 to 50 added only 7 min at 250 °C (40 additional 0.50 s pulses, each followed by a 10 s purge). Over this interval, $T_c$ was 1.02 K lower and RRR fell from 2.98 to 2.13, highlighting the sensitivity of both superconducting and normal-state transport to the treatment history at 250 °C.

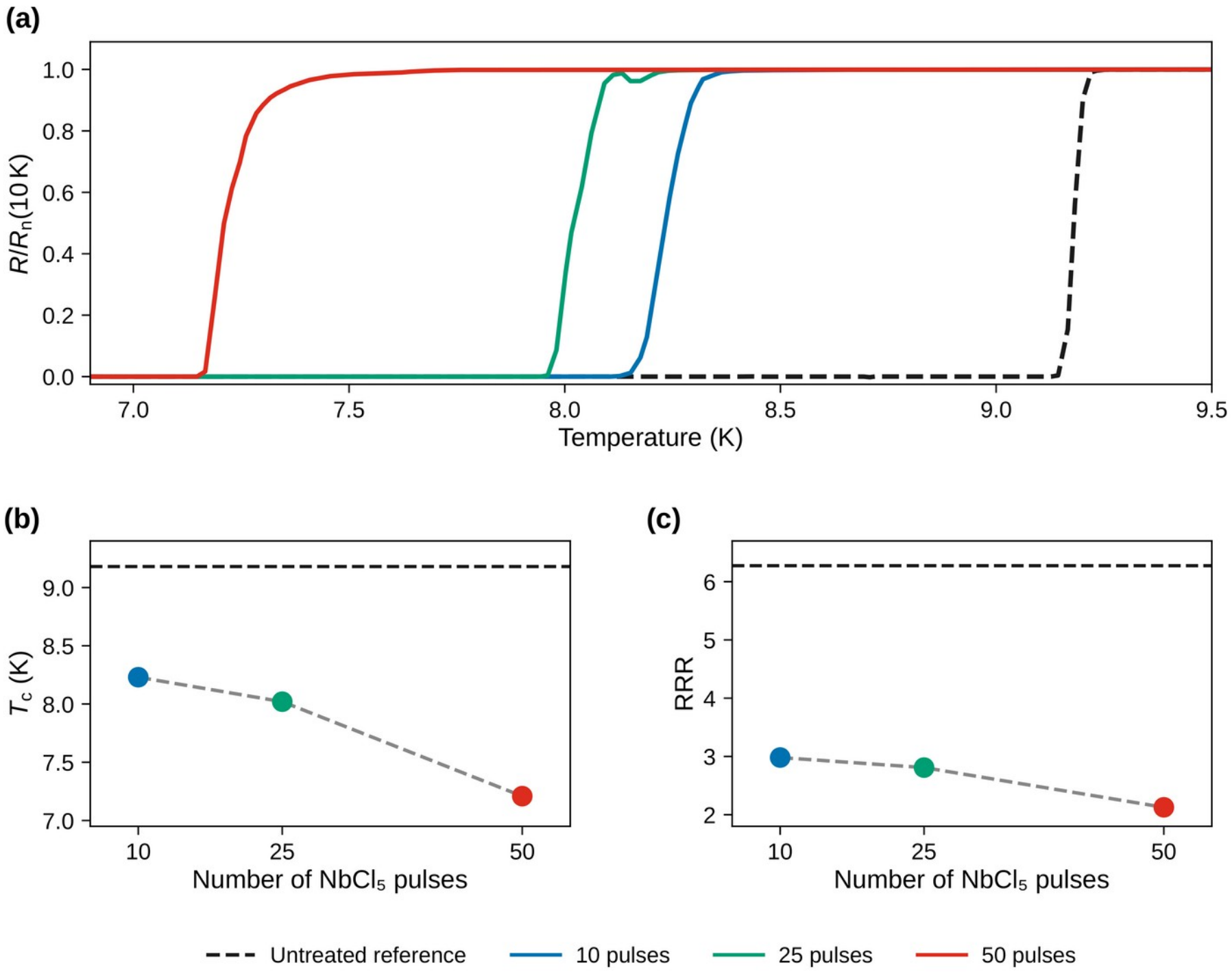

**Figure S7. Effect of $NbCl_5$ pulse number on the superconducting transition and electrical transport of Nb films processed at 250 °C.** (a) Normalized resistance as a function of temperature for the untreated reference and samples exposed to 10, 25, or 50 $NbCl_5$ pulses before $Al_2O_3$ passivation. (b) Corresponding superconducting transition temperature $T_c$. (c) Residual resistivity ratio RRR = $R$(300 K)/$R$(10 K).